\documentclass[preprint,number]{elsarticle}

\usepackage{xparse}

\usepackage[T1]{fontenc}
\usepackage{textcomp}

\usepackage{graphicx}
\usepackage{tikz}
\usepackage{subcaption}

\usepackage{amsmath}
\usepackage{mathtools}
\usepackage{amssymb}
\usepackage{amsthm}
\usepackage{stmaryrd}
\usepackage{mathrsfs}

\usepackage{booktabs}
\usepackage{multirow}

\usepackage{csquotes}
\usepackage[shortlabels]{enumitem}
\usepackage{xcolor}
\usepackage{hyperref}
\usepackage[nameinlink,noabbrev]{cleveref}
\usepackage{lineno}

\usetikzlibrary{positioning,arrows.meta}

\definecolor{purplebox}{RGB}{102, 51, 153}
\definecolor{encoderbg}{RGB}{173, 202, 234}
\definecolor{encoderborder}{RGB}{100, 149, 200}
\definecolor{greenbg}{RGB}{144, 206, 161}
\definecolor{greenborder}{RGB}{80, 160, 100}
\definecolor{neuronblue}{RGB}{70, 120, 200}

\protected\def\commabelow#1{\textcommabelow{#1}}
\theoremstyle{plain}

\newtheorem{corollary}{Corollary}
\newtheorem{proposition}{Proposition}

\theoremstyle{remark}
\newtheorem{remark}{Remark}

\theoremstyle{definition}
\newtheorem{definition}{Definition}

\NewDocumentCommand \dx {O{x}} {\,\mathrm{d} #1}
\NewDocumentCommand \vect {m} {\boldsymbol{#1}}
\NewDocumentCommand \matr {m} {\boldsymbol{#1}}
\NewDocumentCommand \od {m m} {\dfrac{\mathrm{d} #1}{\mathrm{d} #2}}
\NewDocumentCommand \pd {s m m} {%
    \IfBooleanTF#1{\partial_{#3} #2}{\dfrac{\partial #2}{\partial #3}}
}

\NewDocumentCommand \norm {s m} {%
    \IfBooleanTF#1{\lVert #2 \rVert}{\left\lVert #2 \right\rVert}
}
\NewDocumentCommand \abs {s m} {%
    \IfBooleanTF#1{\lvert #2 \rvert}{\left\lvert #2 \right\rvert}
}
\NewDocumentCommand \avg {s m} {%
    \IfBooleanTF#1{\langle #2 \rangle}{\left\langle #2 \right\rangle}
}
\NewDocumentCommand \jump {s m} {%
    \IfBooleanTF#1{\llbracket #2 \rrbracket}{\left\llbracket #2 \right\rrbracket}
}
\NewDocumentCommand \inp {s m} {%
    \IfBooleanTF#1{\langle #2 \rangle}{\left\langle #2 \right\rangle}
}

\DeclareMathOperator{\Rank}{rank}
\DeclareMathOperator{\Span}{span}
\DeclareMathOperator{\Diag}{diag}

\begin{document}

\begin{frontmatter}

\title{Koopman autoencoders for reconstructing and evaluating fractal connectome geometry}

\author[uvt-cs]{Vlad Aramba\commabelow{s}a}
\affiliation[uvt-cs]{
    organization={Department of Computer Science, West University of
        Timi\commabelow{s}oara},
    city={Timi\commabelow{s}oara},
    postcode={300223},
    country={Romania}
}

\author[uvt-icam]{Alexandru Fikl\corref{cor1}}
\ead{alexandru.fikl@e-uvt.ro}
\affiliation[uvt-icam]{
    organization={Institute for Advanced Environmental Research, West University of
        Timi\commabelow{s}oara},
    city={Timi\commabelow{s}oara},
    postcode={300086},
    country={Romania}
}

\author[uvt-cs,uvt-icam]{Eva Kaslik}

\cortext[cor1]{Corresponding author}

\begin{abstract}
Iterating a complex quadratic map coupled by a brain connectome produces a
Mandelbrot-like \emph{equi-M set}, whose geometry has been proposed as a descriptor of
brain networks. It remains unclear whether these sets encode connectome properties
beyond imaging modality and global matrix scale, such as cognitive task or subject
identity. First, we show that rescaling the connectome rescales its equi-M set, that the
set is invariant under node relabeling, and that the orbits are confined to a
numerically low-rank subspace. The equi-M set records only whether each orbit escapes,
but this low-rank structure suggests that the orbits themselves admit a compact
description. We learn such a description with a polar Koopman autoencoder, which
reconstructs equi-M sets across grid resolutions with bounded multi-step rollout errors.
Finally, we measure what equi-M geometry and autoencoder descriptors retain by testing
whether they predict imaging modality, cognitive task, and subject identity on held-out
structural and functional connectomes from the Human Connectome Project, against
connectivity and graph baselines. Equi-M geometry features separate structural from
functional connectomes, as do scale-invariant boundary descriptors alone, so this
separation is not merely a global scale effect. For functional task decoding and subject
fingerprinting, however, they perform at or near the level of a matrix-scale baseline,
while raw connectivity and local graph measures remain stronger. Among these
descriptors, only the node-indexed autoencoder outputs clearly exceed this baseline.
These results are consistent with equi-M sets being low-rank, permutation-invariant
summaries of global connectome properties such as scale and edge sign.
\end{abstract}

\begin{keyword}
Connectome \sep Koopman operator \sep Autoencoder \sep Classification \sep
Fractal geometry \sep Complex quadratic networks
\end{keyword}

\end{frontmatter}


\section{Introduction}
\label{sec:intro}

Macroscale brain connectivity from structural and functional magnetic resonance imaging
(MRI) is commonly represented as a symmetric matrix $\matr{A} \in \mathbb{R}^{d \times
d}$, whose entries record white-matter tracts or statistical dependencies between
parcellated brain regions~\citep{Bullmore2009,Bassett2017,Schaefer2018}. Features
extracted from $\matr{A}$ are widely used to decode cognitive states and to identify
individuals. These features fall broadly into two classes. Node-indexed features, such
as edge weights~\citep{Finn2015,Mansour2021,Hannum2023}, tangent-space
projections~\citep{Varoquaux2013,Pervaiz2020}, and regional graph
measures~\citep{Rubinov2010}, retain the anatomical identity of each region and achieve
high accuracy on both tasks. Permutation-invariant features, such as matrix spectra and
global graph summaries~\citep{Rubinov2010}, instead describe whole-brain organization
without regional labels. As a result, they lose the region-specific connectivity
profiles on which individual identification relies~\citep{Finn2015,Mansour2021}. In
signed functional networks, they also often discard anti-correlations, which carry
discriminative information~\citep{Rubinov2011,Hallquist2019,Kazeminejad2020}. As we
show, the fractal sets studied here are also permutation-invariant features.

A second line of work models dynamics on the connectome. Whole-brain models couple
neural mass or oscillator dynamics through structural
connectivity~\citep{Breakspear2017}. Network control theory studies how inputs to
individual regions steer brain states~\citep{Gu2015}. Data-driven approaches start
instead from measured activity. They fit reduced-order models to
blood-oxygen-level-dependent (BOLD) time series from functional MRI (fMRI) and to neural
recordings~\citep{Brunton2016,Casorso2019}, or track how functional connectivity changes
across brain states over time~\citep{Hutchison2013,Allen2014,Shirer2012,Kirova2025}. In
all of these approaches, the dynamics describe neural activity.

The complex quadratic network (CQN) map~\citep{Radulescu2019,Radulescu2023} uses
dynamics differently. It does not model neural activity. Instead, it treats $\matr{A}$
as the coupling matrix of a discrete-time quadratic map, which serves as a nonlinear
probe of the connectome:
\begin{equation}
\label{eq:intro:cqn}
\begin{cases}
\vect{z}_{n + 1}
    = \vect{f}_c(\vect{z}_n)
    \coloneqq (\matr{A} \vect{z}_n)^2 + c \vect{1}, \\
\vect{z}_0 = \vect{0},
\end{cases}
\end{equation}
where $\vect{z}_n \in \mathbb{C}^d$ is the node state, the squaring is performed
element-wise, and $c \in \mathbb{C}$ is a uniform control parameter. The set of
parameters $c$ with bounded orbits defines the \emph{equi-M set}
$\mathcal{E}(\matr{A})$. Recently, \citet{Radulescu2025} analyzed geometric landmarks
and boundary Fourier descriptors of $\mathcal{E}(\matr{A})$ on Human Connectome Project
(HCP) data. In that proof-of-concept study, group-level comparisons showed statistical
differences between structural and functional connectomes and between resting-state and
emotion-task conditions. These comparisons did not control for global matrix scale,
which directly rescales $\mathcal{E}(\matr{A})$, and were not tested out of sample. It
therefore remains unclear whether equi-M sets encode connectome properties beyond
imaging modality and global matrix scale, such as cognitive task or subject identity,
and how they compare with the connectivity and graph features used in connectome
decoding~\citep{Hannum2023}.

In this work, we first establish which properties of $\matr{A}$ are preserved by the
map~\eqref{eq:intro:cqn}. Rescaling $\matr{A}$ only rescales $\mathcal{E}(\matr{A})$ and
relabeling its nodes leaves the set unchanged, so size-based equi-M features partly
measure global matrix scale, and no equi-M feature can depend on node identity.
Furthermore, orbits
started from $\vect{z}_0 = \vect{0}$ are confined to a numerically low-rank subspace.
However, $\mathcal{E}(\matr{A})$ only records whether each orbit escapes, while the
orbits themselves may retain more information about $\matr{A}$. To test this, we train a
Koopman autoencoder~\citep{Lusch2018,Otto2019,Champion2019} that models the orbits
across the parameter plane. It uses polar observables, which separate the direction of
the state from the logarithm of its norm, so that the asymptotic quadratic growth
becomes approximately affine. Finally, we compare equi-M geometry and autoencoder
descriptors with connectivity and graph features, testing whether each predicts imaging
modality, cognitive task, and subject identity on held-out connectomes.

Equi-M geometry separates structural from functional connectomes, but so does a
baseline built from the matrix scale alone. Scale-invariant Fourier descriptors also
separate the modalities, so boundary shape carries modality information independent of
scale, as conjectured in~\citet{Radulescu2025}. For functional task decoding and subject
fingerprinting, equi-M geometry features perform at or near the level of the
matrix-scale baseline, while raw connectivity and local graph measures remain
substantially stronger~\citep{Hannum2023}. Among the equi-M and autoencoder descriptors,
only the node-indexed terminal magnitudes of the autoencoder clearly exceed this
baseline. These results are consistent with equi-M sets being low-rank,
permutation-invariant summaries of global connectome properties, such as scale and edge
sign.

In summary, the main contributions of this work are:
\begin{enumerate}[a),leftmargin=*,nosep]
\item
A characterization of $\mathcal{E}(\matr{A})$ under rescaling and node relabeling, and
of the trajectory subspace of~\eqref{eq:intro:cqn}, including a bound on the effective
rank of interior orbit snapshots (\Cref{sec:cqn}).

\item
A polar Koopman autoencoder for the parameter-dependent, escaping orbits
of~\eqref{eq:intro:cqn}, for which no finite polynomial Koopman dictionary is invariant.
It combines a parameter-conditioned encoder with a latent operator estimated in closed
form by differentiable ridge regression~\citep{Morton2018}, as in controlled dynamic
mode decomposition (DMDc)~\citep{Proctor2016}. The model reconstructs
$\mathcal{E}(\matr{A})$ with mean intersection-over-union (IoU) of about $0.8$--$0.9$
across connectomes, transfers to finer grids without retraining, and keeps multi-step
rollout errors bounded (\Cref{sec:koopman,sec:results:reconstruction}).

\item
A held-out benchmark of nine feature families on $384$ HCP connectomes from $48$
subjects, with a matrix-scale control (\Cref{sec:results:classification}). It shows that
equi-M geometry separates imaging modalities independently of scale, but does not
improve on the matrix-scale baseline for task decoding or subject fingerprinting.
\end{enumerate}

The remainder of the paper is organized as follows. \Cref{sec:cqn} defines the equi-M
set and establishes its algebraic and trajectory-subspace properties. \Cref{sec:koopman}
develops the Koopman formulation, DMDc baseline, polar observables, and autoencoder
training schedule. \Cref{sec:results} introduces the HCP S1200 dataset and feature
overview, and then evaluates autoencoder reconstruction fidelity, the decoding and
fingerprinting benchmarks, and feature attribution. \Cref{sec:conclusions} discusses
limitations and avenues for improving the classification performance of equi-M geometry
and dynamical features.

\section{Equi-M sets of quadratic connectome dynamics}
\label{sec:cqn}

This section formalizes the discrete-time quadratic dynamical
system~\eqref{eq:intro:cqn} induced by a brain connectome $\matr{A}$ and its equi-M set
$\mathcal{E}(\matr{A})$. It establishes the properties that constrain what
$\mathcal{E}(\matr{A})$ can encode: rescaling $\matr{A}$ rescales
$\mathcal{E}(\matr{A})$ (\Cref{prop:symmetry-scaling}), $\mathcal{E}(\matr{A})$ is
invariant to node relabeling (\Cref{prop:permutation-invariance}), and orbits are
confined to a trajectory subspace generated from $\vect{1}$ that is numerically low-rank
(\Cref{prop:trajectory-subspace,cor:snapshot-svd}).

\subsection{Definition of the equi-M set}
\label{sec:cqn:definition}

The equi-M set of~\eqref{eq:intro:cqn} is defined as
follows~\citep[Definition~1.2]{Radulescu2019}.

\begin{definition}[Equi-M set of a $d$-dimensional CQN] \label{def:cqn:equim}
Let $\matr{A} \in \mathbb{R}^{d \times d}$ be a real symmetric matrix.
Consider the iteration~\eqref{eq:intro:cqn} for $\vect{z}_n \in \mathbb{C}^d$ with
$\vect{z}_0 = \vect{0}$. The corresponding equi-M set is defined by
\begin{equation}
\label{eq:equim}
\mathcal{E}(\matr{A})
\coloneqq
\left\{
  c \in \mathbb{C}
  \;\middle|\;
  \sup_{n \ge 0} \norm{\vect{z}_n}_2 < \infty
\right\},
\end{equation}
where $\|\cdot\|_2$ is the standard Euclidean norm on $\mathbb{C}^d$.
\end{definition}

\begin{figure*}[htbp]
\centering
\begin{subfigure}{0.27\textwidth}
\centering
\includegraphics[width=0.99\textwidth]{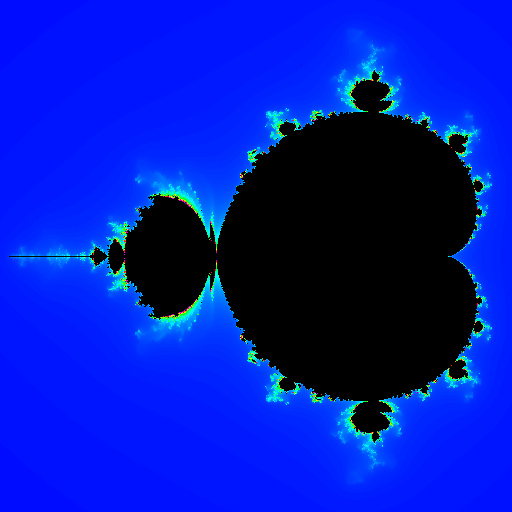}
\includegraphics[width=0.99\textwidth]{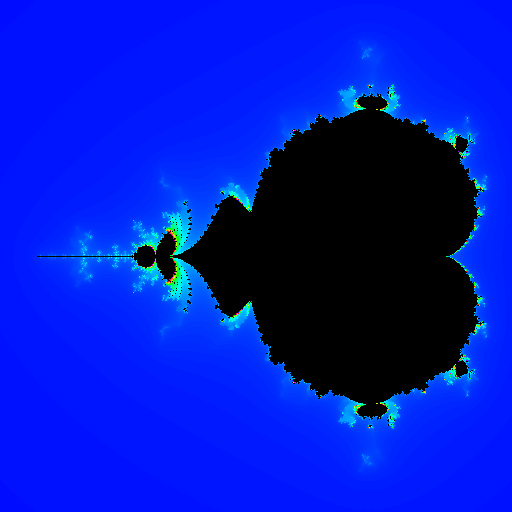}

\caption{Structural.}
\end{subfigure}%
\begin{subfigure}{0.27\textwidth}
\centering
\includegraphics[width=0.99\textwidth]{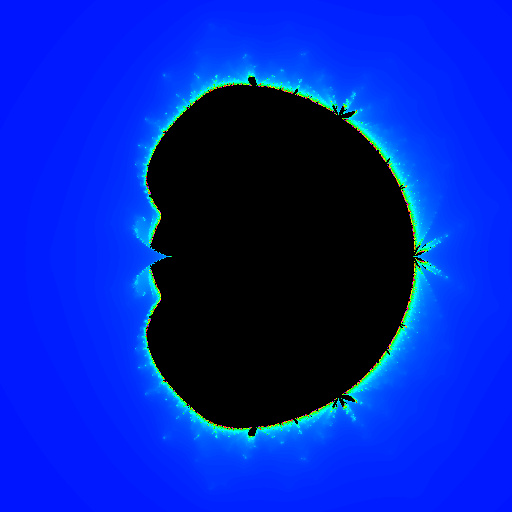}
\includegraphics[width=0.99\textwidth]{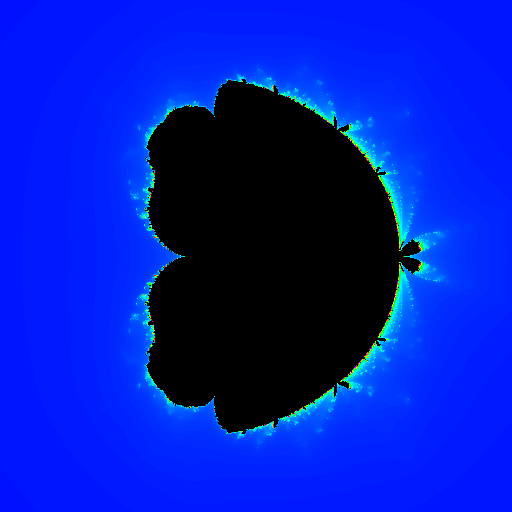}

\caption{Resting state.}
\end{subfigure}%
\begin{subfigure}{0.27\textwidth}
\centering
\includegraphics[width=0.99\textwidth]{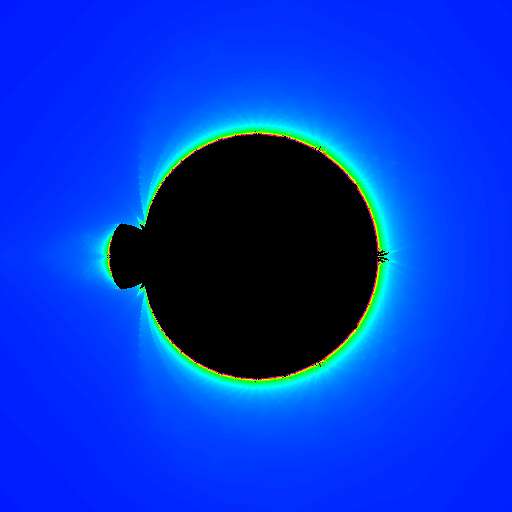}
\includegraphics[width=0.99\textwidth]{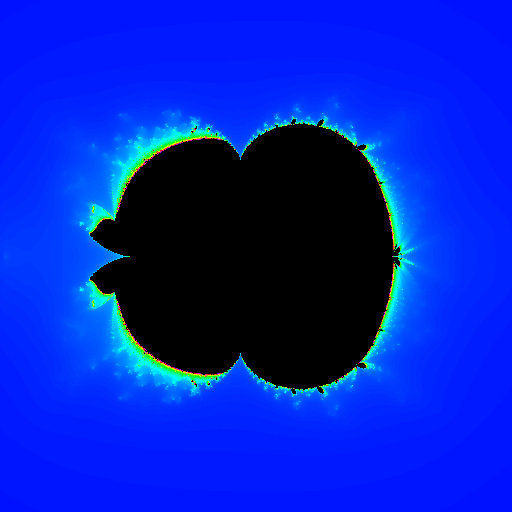}

\caption{Emotion.}
\end{subfigure}

\caption{Representative equi-M sets $\mathcal{E}(\matr{A})$ for structural and functional
connectomes.}
\label{fig:fractals}
\end{figure*}

The set $\mathcal{E}(\matr{A})$ generalizes the classical Mandelbrot set to coupled
networks. For $d = 1$ and $\matr{A} = [a]$, with $a \neq 0$, the map reduces to $z_{n +
1} = a^2 z_n^2 + c$, and $\mathcal{E}(a) = a^{-2} \mathcal{E}(1) \coloneqq a^{-2} \mathcal{M}$
is a rescaling of the scalar Mandelbrot set $\mathcal{M}$ (a special case of
\Cref{prop:symmetry-scaling}). For $d > 1$, network coupling alters this geometry.
Depending on the spectral properties and sign structure of $\matr{A}$, the main cardioid
cusp inverts or degenerates, the bounded interior can fragment into disconnected
components, and the boundary contour develops connectivity-dependent fine-scale fractal
structure~\citep{Radulescu2025}. Representative equi-M sets for structural and
functional connectomes are shown in~\Cref{fig:fractals}. In practice, the set is
approximated on a finite grid in the parameter plane by iterating the map for at most
$N$ steps with an escape radius $R_{\mathrm{esc}}$ (see~\Cref{prop:escape-radius}).

\subsection{Trajectory subspace}
\label{sec:cqn:trajectory}

With the zero initialization $\vect{z}_0 = \vect{0}$, the state iterate $\vect{z}_n$ of the
quadratic map~\eqref{eq:intro:cqn} is a polynomial in $c \in
\mathbb{C}$ with vector coefficients, whose degree doubles at every iteration.

\begin{proposition} \label{prop:degree}
Let $\vect{z}_0 = \vect{0}$. For every $n \ge 1$, each coordinate of the iterate
$\vect{z}_n$ in~\eqref{eq:intro:cqn} is a polynomial in $c \in \mathbb{C}$ of degree at
most $2^{n - 1}$. If $\matr{A}$ is non-singular, then at least one coordinate of
$\vect{z}_n$ has degree exactly $2^{n - 1}$. In particular, there exist vectors
$\vect{v}_{n, k}(\matr{A}) \in
\mathbb{R}^d$ such that
\begin{equation}
\label{eq:polynomial}
\vect{z}_n(c) = \sum_{k = 1}^{2^{n - 1}} c^k \, \vect{v}_{n, k}(\matr{A}).
\end{equation}
\end{proposition}

\begin{proof}
We proceed by induction on $n$. For $n = 1$, $\vect{z}_1(c) = c \vect{1}$, so the
statement holds with $\vect{v}_{1, 1}(\matr{A}) = \vect{1}$. If each coordinate of
$\vect{z}_n(c)$ is a polynomial in $c$ of degree at most $p_n$, then the element-wise
squaring $(\matr{A} \vect{z}_n(c))^2$ has polynomial degree at most $2 p_n$, because
linear combinations preserve the degree while squaring doubles it. Adding $c \vect{1}$ does
not increase this bound for $p_n \ge 1$. Hence $p_{n + 1} \le 2 p_n$ with $p_1 = 1$,
yielding $p_n \le 2^{n - 1}$ for all $n \ge 1$. If $\matr{A}$ is non-singular, the
top-degree term of $(\matr{A}\vect{z}_n)^2$ is $(\matr{A}\vect{v}_{n, 2^{n - 1}})^2$,
which is non-zero whenever $\vect{v}_{n, 2^{n - 1}} \ne \vect{0}$. Since
$\vect{v}_{1, 1} = \vect{1}$ and $\matr{A}$ is non-singular, induction gives
$\vect{v}_{n, 2^{n - 1}} \ne \vect{0}$ for all $n \ge 1$.
\end{proof}

Since the degree of $\vect{z}_n(c)$ grows strictly at every iteration for non-singular
$\matr{A}$, no finite basis of functions of $c$ can represent the trajectory for all $n
\ge 1$. Moreover, all coefficient vectors $\vect{v}_{n, k}(\matr{A})$ derive from the
all-ones vector $\vect{1}$ through a quadratic recurrence, which restricts every
trajectory to the subspace $\mathcal{P}(\matr{A})$ defined in
\Cref{prop:trajectory-subspace}.

\begin{proposition}[Algebraic recurrence and trajectory subspace]
\label{prop:trajectory-subspace}
Let $\vect{z}_0 = \vect{0}$. The coefficient vectors $\vect{v}_{n, k}(\matr{A})$
in~\eqref{eq:polynomial} satisfy $\vect{v}_{n, 1}(\matr{A}) = \vect{1}$ for all $n \ge 1$,
and the quadratic recurrence
\begin{equation}
\label{eq:v-recurrence}
\vect{v}_{n + 1, k}(\matr{A})
=
\sum_{i = 1}^{k - 1} (\matr{A}\vect{v}_{n, i}(\matr{A})) \odot (\matr{A}\vect{v}_{n, k - i}(\matr{A}))
\quad \text{for } 2 \le k \le 2^n,
\end{equation}
with the convention that $\vect{v}_{n, j}(\matr{A}) \coloneqq \vect{0}$ for $j > 2^{n - 1}$, and
where $\odot$ denotes element-wise (Hadamard) multiplication. Consequently, for every
parameter $c \in \mathbb{C}$ and all $n \ge 0$, the trajectory state $\vect{z}_n$
lies in the subspace
\begin{equation}
\label{eq:probe-subspace}
\mathcal{P}(\matr{A})
\coloneqq
\Span_{\mathbb{C}}\left\{\vect{v}_{n, k}(\matr{A}) \mid n \ge 1, \; 1 \le k \le 2^{n - 1}\right\}.
\end{equation}
\end{proposition}

\begin{proof}
Substituting the expansion~\eqref{eq:polynomial} into the map~\eqref{eq:intro:cqn} gives
\begin{equation*}
\vect{z}_{n + 1}(c)
=
\left( \sum_{i = 1}^{2^{n - 1}} c^i \matr{A} \vect{v}_{n, i}(\matr{A}) \right)^2 + c \vect{1}
=
\sum_{k = 2}^{2^n} c^k \sum_{i = 1}^{k - 1} (\matr{A}\vect{v}_{n, i}(\matr{A})) \odot (\matr{A}\vect{v}_{n, k - i}(\matr{A})) + c \vect{1}.
\end{equation*}
Matching powers of $c$ yields the recurrence~\eqref{eq:v-recurrence}. Because every
$\vect{z}_n(c)$ is a linear combination of $\{\vect{v}_{n, k}(\matr{A})\}_{k = 1}^{2^{n
- 1}}$, the trajectory across all $c \in \mathbb{C}$ is confined to
$\mathcal{P}(\matr{A})$.
\end{proof}

The recurrence~\eqref{eq:v-recurrence} shows how the trajectories depend on $\matr{A}$:
$\vect{z}_1 = c\vect{1}$ is independent of $\matr{A}$, the second iterate $\vect{z}_2 =
c^2 (\matr{A}\vect{1})^2 + c\vect{1}$ depends on $\matr{A}$ only through its row
sums $\matr{A}\vect{1}$, and subsequent iterates apply $\matr{A}$ repeatedly to Hadamard
products of these row-sum-derived vectors. Connectivity information beyond the row sums
(the node strengths) therefore enters the orbit only indirectly.

Despite being generated by a structured family of vectors, $\mathcal{P}(\matr{A})$
generically spans the entire space $\mathbb{C}^d$. Exceptions include matrices with
equal row sums up to a sign, where every iterate remains in
$\Span_{\mathbb{C}}\{\vect{1}\}$, so $\dim \mathcal{P}(\matr{A}) = 1$. Connectome
matrices generically do not have equal row sums, so their trajectory subspaces span the
entire space (\Cref{prop:full-dim}).


\begin{proposition}[Dimension of $\mathcal{P}(\matr{A})$]
\label{prop:full-dim}
For almost every symmetric matrix $\matr{A} \in \mathbb{R}^{d \times d}$, the trajectory
subspace $\mathcal{P}(\matr{A})$ has full dimension, i.e.
\begin{equation*}
\dim \mathcal{P}(\matr{A}) = d.
\end{equation*}
In particular, the first $d$ coefficient vectors $\vect{v}_{n, j}(\matr{A})$, for
$n \coloneqq \lceil \log_2 d\rceil + 1$ and $1 \le j \le d$, are linearly independent.
\end{proposition}

\begin{proof}
Let $\matr{V}(\matr{A}) \coloneqq (\vect{v}_{n, 1}(\matr{A}), \dots, \vect{v}_{n,
d}(\matr{A})) \in \mathbb{R}^{d \times d}$ contain the first $d$ coefficient vectors
defined in~\Cref{prop:trajectory-subspace}. It suffices to show that $\det
\matr{V}(\matr{A}) \ne 0$ for almost every symmetric $\matr{A}$ to have $\dim
\mathcal{P}(\matr{A}) = d$. By the recurrence~\eqref{eq:v-recurrence}, each coordinate
of $\vect{v}_{N, k}(\matr{A})$ is a polynomial in the entries of $\matr{A}$. Hence, the
determinant $\det \matr{V}(\matr{A})$ is also a polynomial in the matrix entries.
Because the zero set of a non-trivial polynomial has measure zero, it suffices to
find one symmetric matrix $\matr{A}$ with $\det \matr{V}(\matr{A}) \ne 0$.

We choose a diagonal matrix $\matr{A} \coloneqq \Diag(a_1, \dots, a_d)$. Then, the
iteration~\eqref{eq:intro:cqn} decouples into $d$ scalar maps $z_{n + 1, i} = (a_i z_{n,
i})^2 + c$. The recurrence~\eqref{eq:v-recurrence} yields $(\vect{v}_{n, k})_i =
\gamma_{n, k} (a_i^2)^{k - 1}$, for constants $\gamma_{n, k} > 0$ independent of
$\matr{A}$. Therefore, the matrix $\matr{V}(\matr{A})$ factors into a positive diagonal
matrix $\Diag(\gamma_{N, 1}, \dots, \gamma_{N, d})$ and a Vandermonde
matrix. Its determinant is given by
\begin{equation*}
\det \matr{V}(\matr{A})
=
\left( \prod_{k = 1}^d \gamma_{N, k} \right) \prod_{1 \le i < j \le d} (a_j^2 - a_i^2).
\end{equation*}
Choosing $0 < a_1 < \cdots < a_d$ makes this determinant strictly positive. Thus, $\dim
\mathcal{P}(\matr{A}) = d$ for almost every symmetric $\matr{A}$.
\end{proof}

\begin{figure*}[htbp]
\centering
\begin{subfigure}{0.27\textwidth}
\centering
\includegraphics[width=0.99\textwidth]{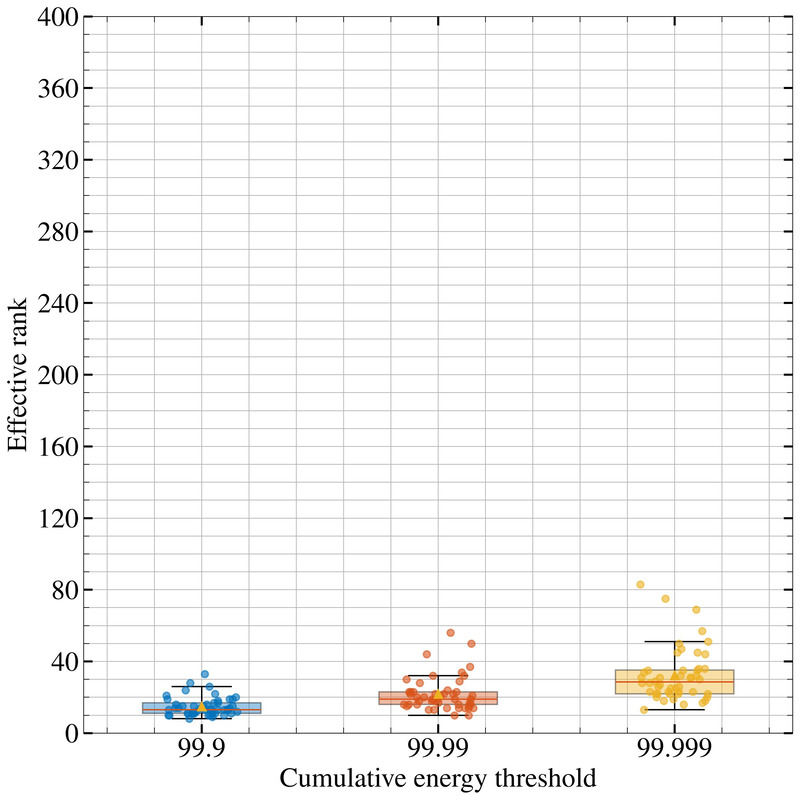}

\caption{Structural.}
\end{subfigure}%
\begin{subfigure}{0.27\textwidth}
\centering
\includegraphics[width=0.99\textwidth]{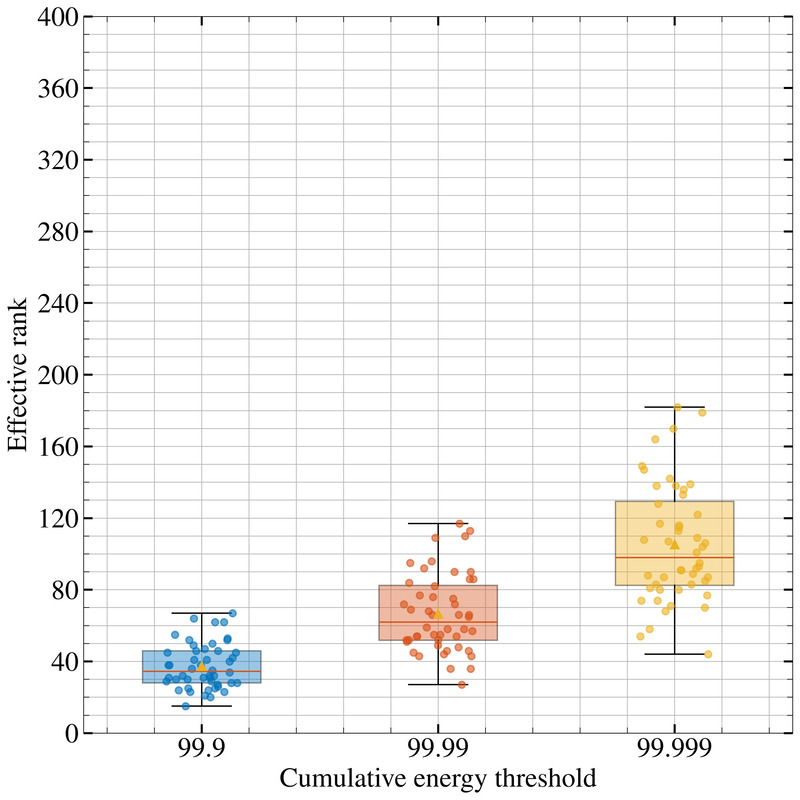}

\caption{Resting state.}
\end{subfigure}%
\begin{subfigure}{0.27\textwidth}
\centering
\includegraphics[width=0.99\textwidth]{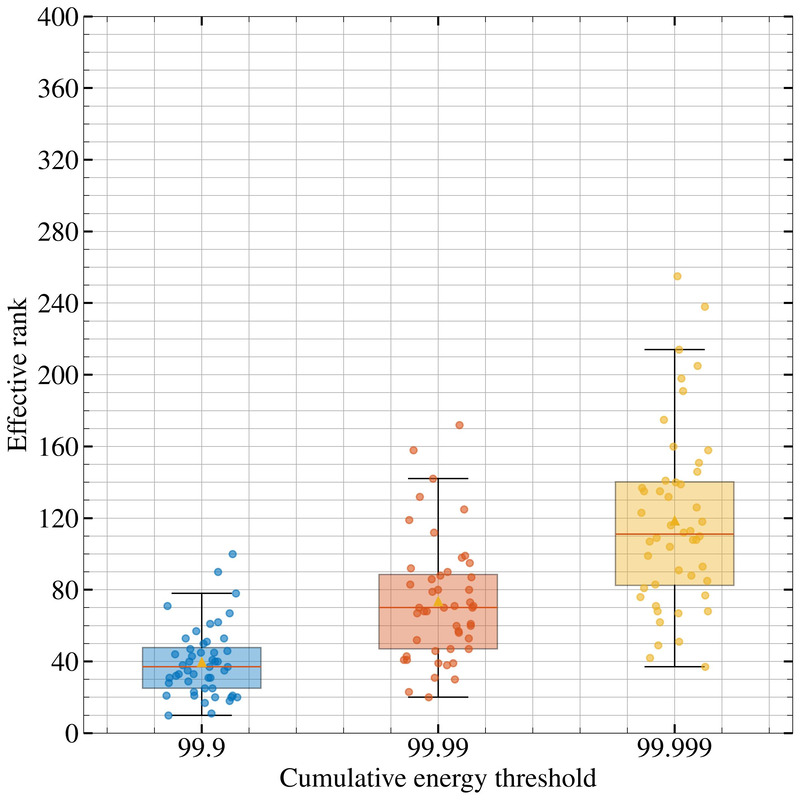}

\caption{Emotion.}
\end{subfigure}

\caption{Effective rank as a function of the spectral-energy threshold of the trajectory
snapshot matrices for the connectome classes displayed in~\Cref{fig:fractals}. The
trajectories are represented as interleaved real snapshots (see~\Cref{sec:koopman:dmdc})
and a real singular value decomposition is performed to estimate the effective rank (the
maximum rank is $2 d = 400$).}
\label{fig:spectral_energy_rank}
\end{figure*}

Although \Cref{prop:full-dim} establishes that $\dim \mathcal{P}(\matr{A}) = d$ for
almost every symmetric $\matr{A}$, this full dimension is not numerically accessible at
finite horizon and floating-point precision. In~\Cref{fig:spectral_energy_rank},
trajectory snapshot matrices from the connectomes in~\Cref{sec:features:hcp} exhibit an
effective rank $r \approx 50$ at $99.99\%$ spectral energy for functional connectomes
and $r \approx 10$ for structural connectomes (out of $2d = 400$ interleaved
dimensions). In the structural case, nonnegative edge weights avoid the sign
cancellations of signed functional matrices, so amplification drives faster escape and
confines pre-escape orbits to an even smaller subspace. \Cref{prop:trajectory-approximation}
shows that bounded trajectories can be approximated within a geometrically decaying
subspace. This directly gives a bound on the effective rank of the snapshots
in~\Cref{cor:snapshot-svd}.

\begin{proposition}[Approximation of bounded trajectories]
\label{prop:trajectory-approximation}
Let $\matr{A} \in \mathbb{R}^{d \times d}$ be a real symmetric
matrix driving~\eqref{eq:intro:cqn}. Suppose there exist $R > 0$, $C > 0$, and a fixed
finite horizon $N \ge 1$ such that $\norm{\vect{z}_n(c)}_2 \le R$ for all $\abs{c} \le C$
and $1 \le n \le N$. For any degree $K \ge 1$, define the truncated subspace
\begin{equation}
\label{eq:prefix-subspace}
\mathcal{P}_K(\matr{A})
\coloneqq
\Span_{\mathbb{C}}\left\{\vect{v}_{n, k}(\matr{A}) \mid 1 \le n \le k \le K\right\}
\subset \mathcal{P}(\matr{A}),
\end{equation}
which has dimension $\dim \mathcal{P}_K(\matr{A}) \le K(K + 1)/2$ independently of $d$
and $N$. Then, for any $\rho \in (0, 1)$ and $\abs{c} \le \rho C$, there exists
$\tilde{\vect{z}}_n(c) \in \mathcal{P}_K(\matr{A})$ such that
\begin{equation}
\label{eq:prefix-approx}
\norm{\vect{z}_n(c) - \tilde{\vect{z}}_n(c)}_2 \le R \frac{\rho^{K + 1}}{1 - \rho}.
\end{equation}
\end{proposition}

\begin{proof}
By~\Cref{prop:degree}, we know that $\vect{z}_n(c)$ is a polynomial in $c \in \mathbb{C}$.
Therefore, we have that
\[
\left.\od{^k \vect{z}_n(c)}{c^k}\right|_{c = 0} =
    k! \vect{v}_{n, k}(\matr{A}).
\]
By the Cauchy integral formula, for any unit vector $\vect{y} \in \mathbb{C}^d$, we then have that
\[
|\inp{\vect{y}, \vect{v}_{n, k}(\matr{A})}| =
\left|\frac{1}{2\pi \mathrm{i}} \oint_{\abs{c} = C} \frac{\inp{\vect{y}, \vect{z}_n(c)}}{c^{k + 1}} \dx[c]\right|
\le \frac{1}{C^k} \sup_{|c| = C} \|\vect{z}_n(c)\|_2 \le \frac{R}{C^k},
\]
where $\inp{\cdot, \cdot}$ is the standard inner product on $\mathbb{C}^d$. Taking the
supremum over unit vectors $\vect{y} \in \mathbb{C}^d$ gives $\norm{\vect{v}_{n,
k}(\matr{A})}_2 \le R C^{-k}$. We consider a truncated trajectory
\[
\tilde{\vect{z}}_n(c) \coloneqq \sum_{k = 1}^{\min(K, 2^{n - 1})} c^k \vect{v}_{n, k}(\matr{A}),
\]
which a priori does not belong to $\mathcal{P}_K(\matr{A})$, since $\vect{v}_{n, k}$ for
$n > k$ is not one of the generating vectors. However,
by~\Cref{prop:trajectory-subspace} we have that $\vect{v}_{n, k}(\matr{A}) =
\vect{v}_{k, k}(\matr{A})$, for every $1 \le k \le K$ and $n > k$. Therefore,
$\tilde{\vect{z}}_{n}(c) \in \mathcal{P}_K(\matr{A})$. Finally, for $|c| \le \rho C$, we
get the desired result
\begin{equation*}
\norm{\vect{z}_n(c) - \tilde{\vect{z}}_n(c)}_2
\le \sum_{k = K + 1}^{2^{n - 1}} \abs{c}^k \norm{\vect{v}_{n, k}(\matr{A})}_2
\le R \sum_{k = K + 1}^{\infty} \rho^k
= R \frac{\rho^{K + 1}}{1 - \rho}.
\end{equation*}
\end{proof}

Because~\Cref{prop:trajectory-approximation} approximates interior orbits within an error
that decays geometrically, it directly bounds the effective rank of snapshot matrices,
as made explicit below.

\begin{corollary}
\label{cor:snapshot-svd}
Under the hypotheses of~\Cref{prop:trajectory-approximation}, let $\matr{Z} \in
\mathbb{C}^{d \times M}$ be any snapshot matrix formed from $M$ states $\vect{z}_n(c)$
with $\abs{c} \le \rho C$ and $1 \le n \le N$. Then the singular values of $\matr{Z}$
beyond rank $r \coloneqq K(K + 1)/2$ satisfy
\begin{equation}
\label{eq:prefix-svd}
\sum_{j > r} \sigma_j(\matr{Z})^2
\le M \left(\frac{R \rho^{K + 1}}{1 - \rho}\right)^2.
\end{equation}
\end{corollary}

\begin{proof}
Let $\matr{\Pi}_{\mathcal{P}_K}$ be the orthogonal projector onto
$\mathcal{P}_K(\matr{A})$. Because each column $\vect{z}_m$ of $\matr{Z}$ satisfies
$\norm{\vect{z}_m - \matr{\Pi}_{\mathcal{P}_K}\vect{z}_m}_2 \le R \rho^{K + 1} / (1 -
\rho)$ by~\eqref{eq:prefix-approx} and $\Rank(\matr{\Pi}_{\mathcal{P}_K}\matr{Z}) \le
\dim_{\mathbb{C}} \mathcal{P}_K(\matr{A}) \le r$, we have $\norm{\matr{Z} -
\matr{\Pi}_{\mathcal{P}_K}\matr{Z}}_F^2 \le M \bigl(R \rho^{K + 1} / (1 -
\rho)\bigr)^2$. The Eckart--Young--Mirsky theorem then yields~\eqref{eq:prefix-svd}.
\end{proof}

The bounded orbit disk required by~\Cref{prop:trajectory-approximation} always exists,
since $\vect{z} = \vect{0}$ is a superattracting fixed point of $\vect{f}_0$, so orbits
remain bounded for sufficiently small $\abs{c}$. Therefore, reaching the full
algebraic dimension $d$ in~\Cref{prop:full-dim} requires resolving high-degree terms
$c^k \vect{v}_{n, k}(\matr{A})$ up to $k = d$. \eqref{eq:prefix-svd} shows that the
spectral energy beyond rank $K (K + 1)/2$ decays geometrically in $K$, so this is
generally not possible in finite precision arithmetic. Note
that~\Cref{prop:trajectory-approximation} does not apply near the boundary, where the
trajectories remain only empirically low rank, as seen
in~\Cref{fig:spectral_energy_rank}.

\subsection{Algebraic properties}
\label{sec:cqn:properties}

The algebraic structure of the map~\eqref{eq:intro:cqn} also implies symmetry, scaling,
permutation invariance, and escape properties for the equi-M set
$\mathcal{E}(\matr{A})$.

\begin{proposition}[Symmetry and quadratic scaling]
\label{prop:symmetry-scaling}
Let $\matr{A} \in \mathbb{R}^{d \times d}$ be a real matrix that defines the
equi-M set $\mathcal{E}(\matr{A})$ (see \Cref{def:cqn:equim}). Then,
\begin{enumerate}[label=(\roman*)]
\item Reflection symmetry. The set $\mathcal{E}(\matr{A})$ is symmetric with respect to
the real axis:
\begin{equation}
\label{eq:reflection-symmetry}
c \in \mathcal{E}(\matr{A}) \iff \bar{c} \in \mathcal{E}(\matr{A}).
\end{equation}
\item Quadratic scaling law. For every scalar $\alpha \in \mathbb{R} \setminus \{0\}$,
\begin{equation}
\label{eq:scaling-law}
\mathcal{E}(\alpha \matr{A}) = \frac{1}{\alpha^2} \, \mathcal{E}(\matr{A}).
\end{equation}
\end{enumerate}
\end{proposition}

\begin{proof}
\begin{enumerate}[label=(\roman*)]
\item
Reflection symmetry. Since $\matr{A}$ is real and $\vect{z}_0 = \vect{0}$, complex
conjugation of~\eqref{eq:intro:cqn} gives $\vect{z}_1(\bar{c}) = \bar{c} \vect{1} =
\overline{\vect{z}_1(c)}$. By induction, if $\vect{z}_n(\bar{c}) =
\overline{\vect{z}_n(c)}$, then
\begin{equation*}
\vect{z}_{n + 1}(\bar{c})
    = (\matr{A}\vect{z}_n(\bar{c}))^2 + \bar{c}\vect{1}
    = \overline{(\matr{A}\vect{z}_n(c))^2 + c\vect{1}}
    = \overline{\vect{z}_{n + 1}(c)}.
\end{equation*}

Because $\norm*{\overline{\vect{z}_n(c)}}_2 = \norm*{\vect{z}_n(c)}_2$, the supremum $\sup_{n
\ge 0} \norm*{\vect{z}_n(\bar{c})}_2$ is finite if and only if $\sup_{n \ge 0}
\norm*{\vect{z}_n(c)}_2$ is finite, proving~\eqref{eq:reflection-symmetry}.

\item
Scaling law. Consider the coupling matrix $\alpha \matr{A}$ with parameter $c$, and
define $\vect{w}_n \coloneqq \alpha^2 \vect{z}_n$ and $\tilde{c} \coloneqq \alpha^2 c$.
Multiplying $\vect{z}_{n + 1} = (\alpha \matr{A}\vect{z}_n)^2 + c\vect{1}$ by $\alpha^2$
yields
\begin{equation*}
\alpha^2 \vect{z}_{n + 1} = \alpha^4 (\matr{A}\vect{z}_n)^2 + \alpha^2 c\vect{1} = (\matr{A}(\alpha^2 \vect{z}_n))^2 + (\alpha^2 c)\vect{1},
\end{equation*}
which is equivalent to $\vect{w}_{n + 1} = (\matr{A}\vect{w}_n)^2 + \tilde{c}\vect{1}$,
with $\vect{w}_0 = \vect{0}$. For $\alpha \ne 0$, $\sup_{n \ge 0} \|\vect{z}_n\|_2 <
\infty$ if and only if $\sup_{n \ge 0} \|\vect{w}_n\|_2 < \infty$, which is true if and
only if $\tilde{c} \in \mathcal{E}(\matr{A})$. Since $\tilde{c} = \alpha^2 c$, we
conclude that $c \in \mathcal{E}(\alpha\matr{A}) \iff c \in
\alpha^{-2}\mathcal{E}(\matr{A})$.
\end{enumerate}
\end{proof}

The scaling law~\eqref{eq:scaling-law} shows that a uniform scaling of connectome
weights by $\alpha$ quadratically dilates or contracts the equi-M set by $\alpha^{-2}$
without altering its shape. This relation allows comparative analyses to normalize for
global scale $\alpha$, isolating differences in shape from differences in overall
coupling magnitude. The influence of magnitude on equi-M geometry was emphasized,
but not proved, in the connectome analysis of~\citet{Radulescu2023}.

\begin{proposition}[Permutation invariance]
\label{prop:permutation-invariance}
Let $\matr{A} \in \mathbb{R}^{d \times d}$ be a real matrix defining the
equi-M set $\mathcal{E}(\matr{A})$. Then, for every permutation matrix $\matr{\Pi} \in
\mathbb{R}^{d \times d}$,
\begin{equation}
\label{eq:permutation-invariance}
\mathcal{E}(\matr{\Pi} \matr{A} \matr{\Pi}^T) = \mathcal{E}(\matr{A}).
\end{equation}
\end{proposition}

\begin{proof}
For any permutation matrix $\matr{\Pi}$, define $\vect{w}_n \coloneqq
\matr{\Pi}\vect{z}_n$. We have
$(\matr{\Pi} \vect{z}) \odot (\matr{\Pi} \vect{z}) = \matr{\Pi}(\vect{z} \odot
\vect{z})$ for all $\vect{z} \in \mathbb{C}^d$, as well as $\matr{\Pi}\vect{1} =
\vect{1}$ and $\matr{\Pi}^T \matr{\Pi} = \matr{I}$. Multiplying~\eqref{eq:intro:cqn}
by $\matr{\Pi}$ gives
\begin{equation*}
\vect{w}_{n+1}
    = \matr{\Pi} ((\matr{A}\vect{z}_n) \odot (\matr{A} \vect{z}_n) + c\vect{1})
    = (\matr{\Pi}\matr{A}\matr{\Pi}^T \vect{w}_n)^2 + c\vect{1},
\end{equation*}
with initial condition $\vect{w}_0 = \matr{\Pi}\vect{0} = \vect{0}$. Thus, $\vect{w}_n$
is the orbit generated by the conjugated matrix $\matr{\Pi}\matr{A}\matr{\Pi}^T$ at the
same parameter $c$. Because permutation matrices preserve the Euclidean norm, the orbit
$\vect{w}_n$ is bounded if and only if $\vect{z}_n$ is bounded, so $c \in
\mathcal{E}(\matr{\Pi} \matr{A} \matr{\Pi}^T)$ if and only if $c \in
\mathcal{E}(\matr{A})$.
\end{proof}

The permutation invariance of $\mathcal{E}(\matr{A})$ means that the set is unchanged
under arbitrary node relabeling, so isomorphic graphs yield identical equi-M sets.
However, in neuroimaging applications, where nodes correspond to standardized anatomical
regions, connectome fingerprinting relies on the node identities, as shown
in~\citet{Finn2015,Mansour2021}. The consequences for subject-level decoding are quantified
in~\Cref{sec:results}. Next, we establish a sufficient condition for trajectory escape,
extended from the two-dimensional proof in~\citet{Radulescu2026}.

\begin{proposition}[Escape radius of $\mathcal{E}(\matr{A})$]
\label{prop:escape-radius}
Let $\matr{A} \in \mathbb{R}^{d \times d}$ have smallest singular value
$\sigma_{\min}(\matr{A}) > 0$. For any parameter $c \in \mathbb{C}$, let
\begin{equation}
\label{eq:escape-radius}
R(\matr{A}, c) \coloneqq \max\left\{|c|\sqrt{d}, \, \frac{2\sqrt{d}}{\sigma_{\min}(\matr{A})^2}\right\}.
\end{equation}
If there exists $N \ge 0$ such that $\|\vect{z}_N\|_2 > R(\matr{A}, c)$, then
$\|\vect{z}_{n + 1}\|_2 > \|\vect{z}_n\|_2$ for all $n \ge N$. In particular, $c \notin
\mathcal{E}(\matr{A})$.
\end{proposition}

\begin{proof}
Applying the reverse triangle inequality and the norm bounds
$\|(\matr{A}\vect{z}_n)^2\|_2 = \|\matr{A}\vect{z}_n\|_4^2 \ge d^{-1/2}
\|\matr{A}\vect{z}_n\|_2^2 \ge d^{-1/2}\sigma_{\min}(\matr{A})^2 \|\vect{z}_n\|_2^2$
to~\eqref{eq:intro:cqn} yields
\begin{equation*}
\frac{\|\vect{z}_{n + 1}\|_2}{\|\vect{z}_n\|_2}
    \ge \frac{\|(\matr{A}\vect{z}_n)^2\|_2 - |c|\|\vect{1}\|_2}{\|\vect{z}_n\|_2}
    \ge \frac{\sigma_{\min}(\matr{A})^2}{\sqrt{d}} \|\vect{z}_n\|_2 - \frac{|c|\sqrt{d}}{\|\vect{z}_n\|_2}.
\end{equation*}
For $\|\vect{z}_n\|_2 > R(\matr{A}, c)$, the first term strictly exceeds $2$ and the
second term is strictly less than $1$, giving $\|\vect{z}_{n + 1}\|_2 / \|\vect{z}_n\|_2 >
1$. Thus $(\|\vect{z}_{n + k}\|_2)_{k \ge 0}$ is strictly increasing and bounded below
by $R$. If the sequence converged to a finite limit $l$, taking $k \to \infty$ would
give $1 \ge d^{-1/2}\sigma_{\min}(\matr{A})^2 l - 1$, implying $l \le
2\sqrt{d}/\sigma_{\min}(\matr{A})^2 \le R$, a contradiction. Hence $\lim_{k \to \infty}
\|\vect{z}_{n + k}\|_2 = \infty$ and $R$ is an escape radius for~\eqref{eq:intro:cqn}.
\end{proof}

For the connectome matrices used in this study, the smallest singular values satisfy
$\sigma_{\min}(\matr{A}) \approx 10^{-4}$, rendering the worst-case
bound $R \approx 10^9$~\eqref{eq:escape-radius} too conservative for numerical
computation. The $\sigma_{\min}$ term in~\eqref{eq:escape-radius} is tight only when the
trajectory aligns with near-null singular vectors of $\matr{A}$. As indicated
in~\Cref{sec:cqn:trajectory}, orbits initialized at $\vect{z}_0 = \vect{0}$ and driven by
$c\vect{1}$ are expected to align with dominant network modes rather than near-null
directions, so the quotient $\|\matr{A}\vect{z}_n\|_2 / \|\vect{z}_n\|_2$ along these
trajectories remains
above the worst-case estimate. We therefore take a smaller empirical $R_{\mathrm{esc}}$
as the escape threshold, matching~\citet{Radulescu2025}. In this context, the numerical
equi-M set can deviate from the true $\mathcal{E}(\matr{A})$ in either direction: a
finite iteration cutoff retains points that would escape under further iteration, while
an escape radius $R_{\mathrm{esc}} < R$ can discard points whose orbits would remain
bounded~\citep{Radulescu2023}.

\section{Koopman autoencoder framework}
\label{sec:koopman}

This section develops a Koopman-based reduced-order model of the orbits
of~\eqref{eq:intro:cqn} across the parameter plane. \Cref{sec:koopman:theory} shows that
no finite-dimensional polynomial dictionary is invariant under the Koopman operator of
the map and introduces an escape-rate eigenfunction. \Cref{sec:koopman:dmdc} describes
the linear DMDc baseline and \Cref{sec:koopman:observables} the polar observables
that are used in the autoencoder architecture in~\Cref{sec:koopman:autoencoder}.

\subsection{Koopman theory for complex quadratic maps}
\label{sec:koopman:theory}

For a fixed parameter $c \in \mathbb{C}$, the quadratic map $\vect{f}_c(\vect{z})$
from~\eqref{eq:intro:cqn} is nonlinear in the state $\vect{z} \in \mathbb{C}^d$. The
Koopman operator framework lifts such nonlinear finite-dimensional dynamics into an
infinite-dimensional linear operator acting on a space of scalar observables $g: \mathbb{C}^d
\to \mathbb{C}$~\citep{Mezic2005,Arbabi2017}. Formally, the Koopman operator
$\mathcal{K}_c$ associated with $\vect{f}_c$ is defined as
\begin{equation} \label{eq:koopman}
(\mathcal{K}_c[g])(\vect{z})
    \coloneqq g(\vect{f}_c(\vect{z}))
    = g\bigl((\matr{A}\vect{z})^2 + c\vect{1}\bigr).
\end{equation}

As shown, the Koopman operator $\mathcal{K}_c$ produces degree doubling in state space,
since $g((\matr{A}\vect{z})^2 + c\vect{1})$ has degree $2\deg(g)$, mirroring the forward
orbits and~\Cref{prop:degree}. Thus, no finite-dimensional space containing a non-constant
polynomial, such as the state coordinates $z_i$, is invariant under $\mathcal{K}_c$. For
example, fixed-degree polynomial EDMD dictionaries~\citep{Williams2015} cannot close
exactly. Explicit non-polynomial eigenfunctions still exist, such as the escape-rate
eigenfunction defined below.

\begin{proposition}[Escape-rate eigenfunction]
\label{prop:escape-eigenfunction}
Let $\matr{A} \in \mathbb{R}^{d \times d}$ have smallest singular value $\sigma_{\min}(\matr{A}) > 0$, and let $c \in \mathbb{C}$. The escape-rate function
\begin{equation}
\label{eq:escape-rate}
G_c(\vect{z}) \coloneqq
\lim_{n \to \infty} 2^{-n} \max\bigl(0, \, \log \norm{\vect{f}_c^{n}(\vect{z})}_2\bigr)
\end{equation}
is well defined, continuous on $\mathbb{C}^d$, and satisfies $\mathcal{K}_c[G_c] = 2
G_c$. It vanishes identically on bounded orbits and is strictly positive on escaping
orbits, along which
\begin{equation}
\label{eq:lognorm-law}
\log \norm{\vect{z}_{n + 1}}_2 = 2 \log \norm{\vect{z}_n}_2 + O(1).
\end{equation}
\end{proposition}


\begin{proof}
Let $R$ be the escape radius from~\Cref{prop:escape-radius}. For any $\vect{z}$ with
$\norm{\vect{z}}_2 > R$, norm estimates yield $\norm{\vect{f}_c(\vect{z})}_2 >
\norm{\vect{z}}_2 > R$ and
\[
\frac{\sigma_{\min}(\matr{A})^2}{2\sqrt{d}} \norm{\vect{z}}_2^2
    \le \norm{\vect{f}_c(\vect{z})}_2
    \le \Bigl(\norm{\matr{A}}_2^2 + \frac{\abs{c}\sqrt{d}}{R^2}\Bigr) \norm{\vect{z}}_2^2.
\]
Taking the logarithm yields $\abs{\log \norm{\vect{f}_c(\vect{z})}_2 - 2 \log
\norm{\vect{z}}_2} \le C$, for a constant $C > 0$ that depends on $\matr{A}$ and $c$.
Using that inequality, we conclude that the telescoping differences
\[
\abs{2^{-(n+1)} \log \norm{\vect{z}_{n+1}}_2 - 2^{-n} \log \norm{\vect{z}_n}_2} \le C 2^{-(n+1)}
\]
are geometrically summable, so the sequence in~\eqref{eq:escape-rate} converges
uniformly and $G_c$ is continuous on the escaping basin. Because $\norm{\vect{z}_n}_2 \to
\infty$ on escaping orbits (\Cref{prop:escape-radius}), $\log\norm{\vect{z}_{n_0}}_2 >
C$ for some $n_0$, giving $G_c(\vect{z}) \ge 2^{-n_0}(\log\norm{\vect{z}_{n_0}}_2 - C) >
0$. On bounded orbits, $G_c \equiv 0$. We then have that
\[
\mathcal{K}_c[G_c](\vect{z})
    = G_c(\vect{f}_c(\vect{z}))
    = \lim_{n \to \infty} 2^{-n} \max\left(0, \log\norm*{\vect{f}_c^{n+1}(\vect{z})}_2\right)
    = 2 G_c(\vect{z}),
\]
i.e. $G_c$ is an eigenfunction of $\mathcal{K}_c$ with eigenvalue $2$. To determine the
recurrence for $\log \|\vect{z}_n\|_2$, we let $\vect{z}_n \coloneqq r_n \vect{u}_n$,
for unit $\|\vect{u}_n\|_2 = 1$, and take the norm of~\eqref{eq:intro:cqn}. This gives
\[
r_{n + 1}
    = \|\vect{z}_{n + 1}\|_2
    = \|(\matr{A} \vect{z}_n)^2 + c \vect{1}\|_2
    = r_n^2 \left\|(\matr{A} \vect{u}_n)^2 + \frac{c}{r_n^2} \vect{1}\right\|_2.
\]
Taking the logarithm gives~\eqref{eq:lognorm-law} and defines the additive term, which
for large $r_n$ depends only on $\|\matr{A} \vect{u}_n\|_4^2$, i.e. the direction of
$\vect{z}_n$.
\end{proof}

The escape-rate function $G_c$ is the network analogue of the logarithmic Böttcher
coordinate of the scalar quadratic map~\citep{Milnor2006}.
\Cref{prop:escape-eigenfunction} shows that the asymptotic radial amplitude dynamics
follow the affine doubling relation~\eqref{eq:lognorm-law} in logarithmic coordinates,
up to a direction-dependent $O(1)$ term. This motivates the polar observables
of~\Cref{sec:koopman:observables}, which decouple unit spatial directions from a
logarithmic norm so that both amplitude growth and orientation can be modeled by the
autoencoder.

\begin{remark}[Equi-M level set]
\label{rem:equim-levelset}
Using the escape-rate function from~\Cref{prop:escape-eigenfunction}, the equi-M set can
be equivalently characterized as the zero level set $\mathcal{E}(\matr{A}) = \{c \in
\mathbb{C} \mid G_c(\vect{0}) = 0\}$.
\end{remark}

\subsection{Linear reduced-order models}
\label{sec:koopman:dmdc}

Dynamic mode decomposition (DMD) provides the standard data-driven approach for
approximating the Koopman operator on finite-dimensional
observables~\citep{Tu2014,Kutz2016}. Because the quadratic map~\eqref{eq:intro:cqn} is
driven by the parametric input $c$, an appropriate linear reduced-order formulation is
\emph{controlled dynamic mode decomposition} (DMDc)~\citep{Proctor2016}. To interface
with standard real-valued linear models and neural networks, each complex state
$\vect{z} \in \mathbb{C}^d$ is represented by interleaving its real and imaginary
coordinates:
\begin{equation}
\label{eq:interleaved-state}
\vect{x} \coloneqq \begin{bmatrix} \Re(z_1), & \Im(z_1), & \dots, & \Re(z_d), & \Im(z_d) \end{bmatrix} \in \mathbb{R}^{2d},
\end{equation}
with the parameter encoded as $\vect{c} \coloneqq [\Re(c), \Im(c)]^T \in \mathbb{R}^2$.
Standard DMDc approximates the trajectory via an input-driven linear model:
\begin{equation}
\label{eq:dmdc-model}
\vect{x}_{n+1} \approx \matr{A}_{\mathrm{dmd}} \vect{x}_n + \matr{B}_{\mathrm{dmd}} \vect{c},
\end{equation}
where $\matr{A}_{\mathrm{dmd}} \in \mathbb{R}^{2d \times 2d}$ is the linear state
transition operator and $\matr{B}_{\mathrm{dmd}} \in \mathbb{R}^{2d \times 2}$ captures
the coupling to the parameter input. To identify the operators empirically, we sample
$K$ parameters $c_i \in \mathbb{C}$, $1 \le i \le K$, and iterate each orbit for up to
$N$ steps from $\vect{x}_{i,0} = \vect{0}$. For each orbit $i$, we retain only the
pre-escape trajectory up to step $N_i \coloneqq \max \{ n \le N \mid
\|\vect{x}_{i,k}\|_2 \le R_{\mathrm{esc}} \text{ for all } k \le n \}$. Successive
pre-escape states form per-trajectory snapshot blocks
\begin{equation}
\label{eq:snapshots}
\matr{X}_i \coloneqq [\vect{x}_{i,0}, \dots, \vect{x}_{i,N_i - 1}], \quad
\matr{Y}_i \coloneqq [\vect{x}_{i,1}, \dots, \vect{x}_{i,N_i}]
\in \mathbb{R}^{2d \times N_i},
\end{equation}
together with control blocks $\matr{C}_i \coloneqq [\vect{c}_i, \dots, \vect{c}_i] \in
\mathbb{R}^{2 \times N_i}$. Concatenating the $K$ blocks yields the pooled
snapshots $\matr{X} \coloneqq [\matr{X}_1, \dots, \matr{X}_K]$, $\matr{Y} \coloneqq
[\matr{Y}_1, \dots, \matr{Y}_K] \in \mathbb{R}^{2d \times M}$, and $\matr{C} \coloneqq
[\matr{C}_1, \dots, \matr{C}_K] \in \mathbb{R}^{2 \times M}$, where $M \coloneqq
\sum N_i$ is the total number of pre-escape snapshot pairs. The dynamics then take the
form
\begin{equation}
\label{eq:dmdc-joint}
\matr{Y} \approx \matr{G} \matr{\Omega}
\coloneqq
\begin{bmatrix} \matr{A}_{\mathrm{dmd}} & \matr{B}_{\mathrm{dmd}} \end{bmatrix}
\begin{bmatrix} \matr{X} \\ \matr{C} \end{bmatrix},
\end{equation}
where $\matr{G} \in \mathbb{R}^{2d \times (2d + 2)}$. We use a Tikhonov-regularized
least-squares estimate, which is differentiable and numerically stable when the
snapshot matrix is numerically rank deficient (\Cref{cor:snapshot-svd}):
\begin{equation}
\label{eq:dmdc-solution}
\matr{G} = \matr{Y} \matr{V} (\matr{\Sigma}^2 + \epsilon \matr{I})^{-1} \matr{\Sigma} \matr{U}^T,
\end{equation}
where $\matr{\Omega} = \matr{U} \matr{\Sigma} \matr{V}^T$ is the compact singular value
decomposition of $\matr{\Omega}$ and $\epsilon > 0$ is the ridge parameter. The
eigenvalues and projected mode strengths of $\matr{A}_{\mathrm{dmd}}$ define the DMDc
baseline feature family described in~\ref{app:features}.

By construction, the fit cannot reproduce the quadratic iteration~\eqref{eq:intro:cqn}.
Because every rollout starts at $\vect{x}_0 = \vect{0}$, the fitted model predicts
$\vect{x}_n = \matr{S}_n \vect{c}$, with $\matr{S}_n \in \mathbb{R}^{2d \times 2}$
independent of $\vect{c}$, so the predicted non-escaping set is an intersection of
concentric ellipses. The low effective rank of the snapshot trajectory data
(\Cref{cor:snapshot-svd}) likewise bounds the resolvable model
order, so the fitted spectrum summarizes the $\mathcal{P}(\matr{A})$ dynamics rather than
the spectrum of $\matr{A}$. An analogous affine DMD formulation serves as the latent
operator of the Koopman autoencoder described in~\Cref{sec:koopman:autoencoder}.

\subsection{Polar observables}
\label{sec:koopman:observables}

Because linear models on state coordinates produce trivial non-escaping sets
(\Cref{sec:koopman:dmdc}) and polynomial dictionaries do not close under $\mathcal{K}_c$
(\Cref{sec:koopman:theory}), data-driven reduced-order modeling of~\eqref{eq:intro:cqn}
requires coordinates beyond raw physical states. To decouple spatial patterns from
divergent amplitude scaling, each interleaved state $\vect{x} \in \mathbb{R}^{2d}$ is
transformed into a unit spatial direction $\vect{u}$ on a truncated subspace and a
scaled logarithmic norm $\ell$.

By~\Cref{prop:trajectory-subspace}, connectome trajectories are confined to the subspace
$\mathcal{P}(\matr{A})$, and the trajectory snapshots have small effective numerical
rank (\Cref{cor:snapshot-svd}). To take advantage of this, dominant spatial
directions are extracted via a proper orthogonal decomposition (POD) of the snapshot
matrix $\matr{X}$ from~\Cref{sec:koopman:dmdc}. Truncating its singular value
decomposition to order $p$ yields an orthonormal basis matrix $\matr{V}_{\mathrm{pod}}
\in \mathbb{R}^{2d \times p}$. We then define the spatial direction observable $\vect{u}
\in \mathbb{R}^p$ as
\begin{equation}
\label{eq:observable-direction}
\vect{u} \coloneqq
\begin{cases}
\dfrac{\matr{V}_{\mathrm{pod}}^T \vect{x}}{\norm{\matr{V}_{\mathrm{pod}}^T \vect{x}}_2},
    & \text{if } \norm{\matr{V}_{\mathrm{pod}}^T \vect{x}}_2 > \epsilon_{\mathrm{pod}}
      \text{ and } \norm{\vect{x}}_2 \le R_{\mathrm{esc}}, \\
\vect{0}, & \text{otherwise},
\end{cases}
\end{equation}
where $\epsilon_{\mathrm{pod}} > 0$. In addition, a logarithmic norm observable turns
the asymptotic quadratic escape dynamics (\Cref{prop:escape-eigenfunction}) into an
affine relation, allowing the latent space to track amplitude growth up to the escape
threshold $R_{\mathrm{esc}}$ via affine evolution. The amplitude observable $\ell \in
\mathbb{R}$ is defined as
\begin{equation}
\label{eq:observable-lognorm}
\ell \coloneqq \begin{cases}
\dfrac{\log(\norm{\vect{x}}_2 + \epsilon_0)}{s}, & \text{if } \norm{\vect{x}}_2 \le R_{\mathrm{esc}}, \\
\ell_{\mathrm{clip}}, & \text{if } \norm{\vect{x}}_2 > R_{\mathrm{esc}},
\end{cases}
\end{equation}
where $\epsilon_0 > 0$ regularizes the origin, $s > 0$ scales pre-escape norms, and
$\ell_{\mathrm{clip}} \coloneqq \log(R_{\mathrm{esc}} + \epsilon_0) / s$ is the boundary
amplitude assigned to escaped states. These parameters scale $|\ell|$ to order unity,
matching the unit norm of $\vect{u}$ (see~\Cref{tab:ae-parameters}).

Given predicted observables $(\hat{\vect{u}}, \hat{\ell}) \in \mathbb{R}^p \times
\mathbb{R}$, the interleaved real state $\hat{\vect{x}} \in \mathbb{R}^{2d}$ is
reconstructed by a parameter-free algebraic lifting:
\begin{equation}
\label{eq:recon-state}
\hat{\vect{x}} =
\max\bigl(0, \exp(s \hat{\ell}) - \epsilon_0\bigr)
\matr{V}_{\mathrm{pod}}\frac{\hat{\vect{u}}}{\norm{\hat{\vect{u}}}_2},
\end{equation}
with $\hat{\vect{x}} \coloneqq \vect{0}$ if $\hat{\vect{u}} = \vect{0}$ or $\exp(s
\hat{\ell}) \le \epsilon_0$. Because the columns of $\matr{V}_{\mathrm{pod}}$ form an
orthonormal basis, this reconstruction is exact for all pre-escape states in the
column space of $\matr{V}_{\mathrm{pod}}$ and requires no learned decoder weights.
It also restricts all reconstructions to that known physical subspace.

\subsection{Autoencoder architecture}
\label{sec:koopman:autoencoder}

\begin{figure*}[htbp]
\centering
\resizebox{0.98\linewidth}{!}{%
\def\baselinestretch{0.7}%
\begin{tikzpicture}[
    scale=0.85,
    >=latex,
    node distance=0.5cm,
    purplebox/.style={
        rectangle, fill=purplebox, draw=purplebox,
        text=white, font=\footnotesize, rounded corners=2pt,
        minimum width=2cm, minimum height=0.65cm,
        align=center
    },
    greenbox/.style={
        rectangle, fill=greenbg, draw=greenborder, line width=0.8pt,
        text=black, font=\footnotesize, rounded corners=2pt,
        minimum width=2.8cm, minimum height=0.65cm,
        align=center
    },
    nnbox/.style={
        rectangle, fill=encoderbg, draw=encoderborder, line width=1pt,
        rounded corners=4pt,
        minimum width=2cm, minimum height=2.4cm,
        align=center
    },
    detailbox/.style={
        rectangle, fill=white, draw=encoderborder, line width=0.8pt,
        text=black, font=\scriptsize, rounded corners=2pt,
        align=center
    },
    label/.style={font=\footnotesize\bfseries}
]

\node[anchor=west, font=\bfseries] at (-0.7, 1.6) {(a) Full architecture};

\node[purplebox] (input_state) at (0.6, 0.65) {State $\{\vect{x}_n\}$};
\node[purplebox] (input_ctrl)  at (0.6, -0.65) {Control $c$};

\node[purplebox, fill=purplebox!80!black] (polar) at (3.6, 0.65) {Observables\\ $(\vect{u}_n, \ell_n)$};

\node[nnbox] (encoder) at (7.0, 0) {Encoder\\$\vect{\varphi}_{\vect{\theta}}$};

\node[greenbox] (latent_enc) at (10.7, 0.75) {Encoded latent\\$\vect{g}_n = \vect{\varphi}_{\vect{\theta}}(\vect{u}_n, \ell_n, c)$};
\node[greenbox] (latent_roll) at (10.7, -0.75) {Linear rollout\\$\hat{\vect{g}}_{k + 1} =
\mathcal{L}_{\mathrm{lat}}(\hat{\vect{g}}_{k})$};

\node[nnbox] (decoder) at (14.4, 0) {Decoder\\$\vect{\psi}_{\vect{\phi}}$};

\node[purplebox, fill=purplebox!80!black] (dec_polar) at (17.8, 0.75) {Decoded\\$(\hat{\vect{u}}_n, \hat{\ell}_n)$};
\node[purplebox] (out_recon) at (17.8, -0.75) {State $\{\hat{\vect{x}}_n\}$};

\draw[->, line width=0.8pt] (input_state.east) -- (polar.west);
\draw[->, line width=0.8pt] (polar.east)       -- (encoder.west |- polar.east);
\draw[->, line width=0.8pt] (input_ctrl.east)  -- (encoder.west |- input_ctrl.east);
\draw[->, line width=0.8pt] (encoder.east)     -- (latent_enc.west);
\draw[->, line width=0.8pt] (encoder.east)     -- (latent_roll.west);
\draw[->, line width=0.8pt] (latent_enc.south) -- node[right, font=\scriptsize] {DMDc fit} (latent_roll.north);
\draw[->, line width=0.8pt] (latent_enc.east)  -- (decoder.west |- latent_enc.east);
\draw[->, line width=0.8pt] (latent_roll.east) -- (decoder.west |- latent_roll.east);
\draw[->, line width=0.8pt] (decoder.east)     -- (dec_polar.west);
\draw[->, line width=0.8pt] (dec_polar.south)  -- (out_recon.north);

\draw[dashed, line width=0.7pt, encoderborder] (encoder.south west) -- (2.2, -2.2);
\draw[dashed, line width=0.7pt, encoderborder] (encoder.south east) -- (12, -2.2);

\draw[rounded corners=4pt, dashed, line width=0.8pt, draw=encoderborder, fill=encoderbg!8] (2.2, -2.2) rectangle (12.2, -5.5);
\node[anchor=west, font=\bfseries] at (2.3, -2.5) {(b) Encoder};

\node[purplebox, fill=purplebox!80!black, minimum width=2.2cm] (b_obs) at (3.7, -3.3) {Observables\\ $(\vect{u}_n, \ell_n)$};
\node[purplebox, minimum width=1.5cm] (b_ctrl) at (3.4, -4.5) {Control $c$};
\node[detailbox, minimum width=1.8cm, minimum height=0.65cm] (b_chi) at (7, -4.5) {Polynomials\\ $\vect{\chi}(c)$};

\node[rectangle, fill=encoderbg, draw=encoderborder, line width=1pt, rounded corners=3pt, font=\scriptsize, align=center, minimum width=2.0cm, minimum height=2.0cm] (b_mlp) at (10.6, -3.9) {MLP Encoder};

\draw[->, line width=0.8pt] (b_ctrl.east) -- (b_chi.west);
\draw[->, line width=0.8pt] (b_obs.east)  -- (b_mlp.west |- b_obs.east);
\draw[->, line width=0.8pt] (b_chi.east)  -- (b_mlp.west |- b_chi.east);

\draw[dashed, line width=0.7pt, encoderborder] (decoder.north west) -- (10.2, 2.3);
\draw[dashed, line width=0.7pt, encoderborder] (decoder.north east) -- (18.6, 2.3);

\draw[rounded corners=4pt, dashed, line width=0.8pt, draw=encoderborder, fill=encoderbg!8] (10.2, 2.3) rectangle (19, 5.3);
\node[anchor=west, font=\bfseries] at (10.4, 5.0) {(c) Decoder};

\node[greenbox, minimum width=1.4cm] (c_in) at (11.4, 3.65) {Latent\\ $\vect{g}_n$};

\node[detailbox, minimum width=2.0cm, minimum height=0.65cm] (c_lin) at (14.2, 4.35) {Linear branch\\ $\vect{\psi}_{\mathrm{lin}}(\vect{g}_n)$};
\node[detailbox, minimum width=2.0cm, minimum height=0.65cm] (c_mlp) at (14.2, 2.95) {MLP branch\\ $\vect{\psi}_{\mathrm{mlp}}(\vect{g}_n)$};

\node[circle, draw=encoderborder, fill=white, line width=0.8pt, inner sep=1pt, font=\small\bfseries] (c_sum) at (16.4, 3.65) {$+$};

\node[purplebox, fill=purplebox!80!black, minimum width=1.4cm] (c_out) at (18, 3.65) {Decoded\\ $(\hat{\vect{u}}_n, \hat{\ell}_n)$};

\draw[->, line width=0.8pt] (c_in.east) -- ++(0.4, 0) |- (c_lin.west);
\draw[->, line width=0.8pt] (c_in.east) -- ++(0.4, 0) |- (c_mlp.west);
\draw[->, line width=0.8pt] (c_lin.east) -| (c_sum.north);
\draw[->, line width=0.8pt] (c_mlp.east) -| (c_sum.south);
\draw[->, line width=0.8pt] (c_sum.east) -- (c_out.west);

\end{tikzpicture}%
}
\caption{Architecture of the Koopman autoencoder with DMDc rollout.}
\label{fig:nn-architecture}
\end{figure*}
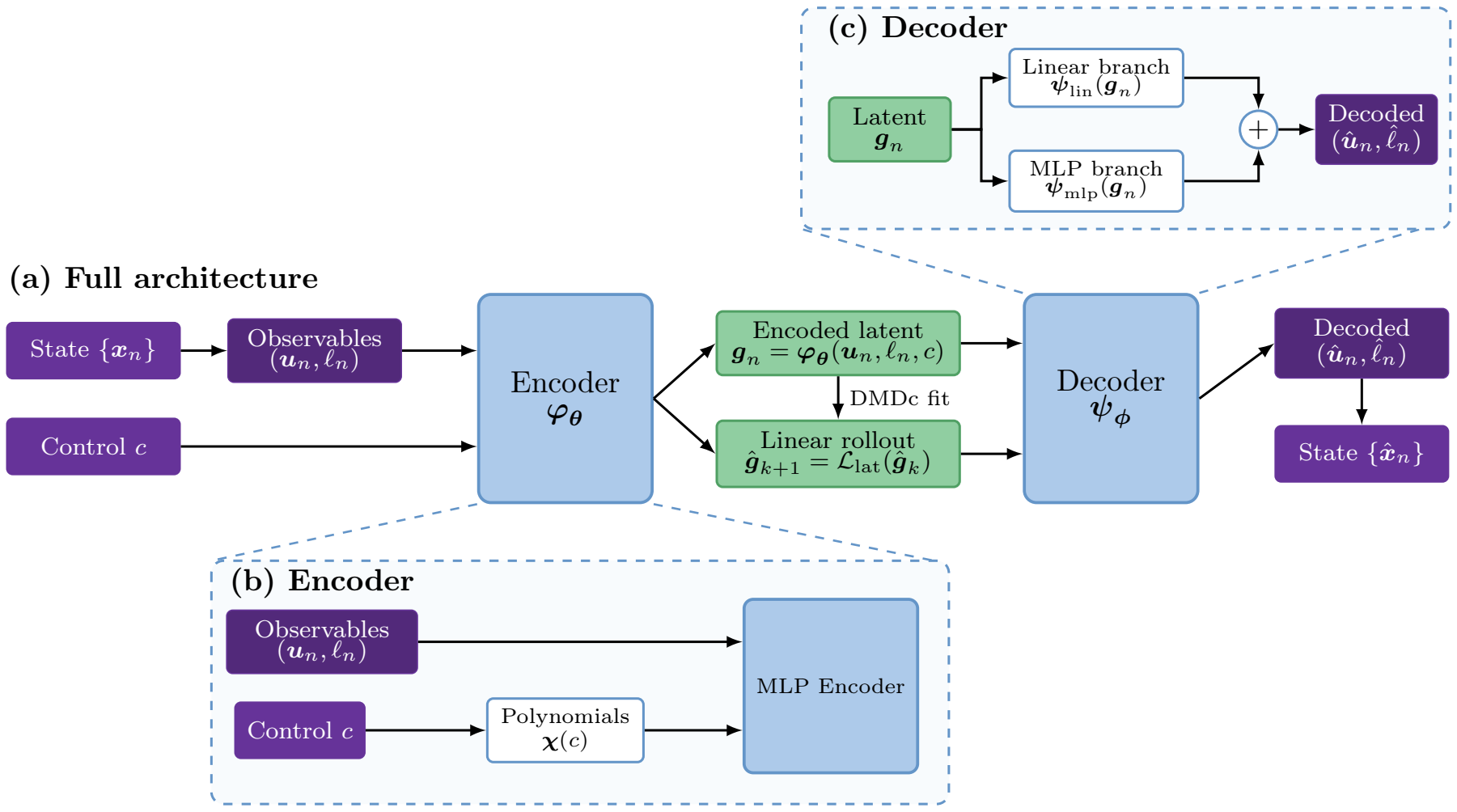

To model parameter-dependent dynamics on the polar observables
from~\Cref{sec:koopman:observables}, we employ a Koopman autoencoder
architecture~\citep{Lusch2018,Otto2019,Champion2019}. Following this framework, the
architecture comprises a multilayer perceptron (MLP) encoder
$\vect{\varphi}_{\vect{\theta}}$, a latent affine operator
$(\matr{A}_{\mathrm{lat}}, \vect{b}_{\mathrm{lat}})$, and a decoder
$\vect{\psi}_{\vect{\phi}}$ (see \Cref{fig:nn-architecture}). Given polar observables
$(\vect{u}_n, \ell_n)$ and parameter $c$, the model advances the observables by one step
via
\begin{equation}
\label{eq:ae-composition}
(\hat{\vect{u}}_{n+1}, \hat{\ell}_{n+1})
= \hat{\vect{F}}_c(\vect{u}_n, \ell_n)
\coloneqq (\vect{\psi}_{\vect{\phi}} \circ \mathcal{L}_{\mathrm{lat}} \circ \vect{\varphi}_{\vect{\theta}, c})(\vect{u}_n, \ell_n),
\end{equation}
where $\mathcal{L}_{\mathrm{lat}}(\vect{g}) \coloneqq \matr{A}_{\mathrm{lat}}\vect{g} +
\vect{b}_{\mathrm{lat}}$ is the latent affine operator and
$\vect{\varphi}_{\vect{\theta}, c}(\vect{u}_n, \ell_n) \coloneqq
\vect{\varphi}_{\vect{\theta}}(\vect{u}_n, \ell_n, c)$. State trajectories in physical
state space are subsequently recovered using~\eqref{eq:recon-state}.

\textbf{Encoder architecture}. The encoder $\vect{\varphi}_{\vect{\theta}}(\vect{u}_n,
\ell_n, c)$ maps the polar observables and normalized parameter $c$ to latent
coordinates $\vect{g}_n \in \mathbb{R}^r$. To account for polynomial degree doubling in
$c$ (\Cref{prop:degree}), the encoder incorporates an internal complex polynomial branch
of depth $L_c$ and feature width $d_c$:
\begin{equation}
\label{eq:complex-branch}
\vect{h}^{(l)}(c) \coloneqq \vect{f}_\alpha\bigl(\matr{W}_c^{(l)} \vect{h}^{(l-1)}(c) + \vect{b}_c^{(l)}\bigr) \in \mathbb{C}^{d_c}, \qquad l \in \{1, \dots, L_c\},
\end{equation}
with $\vect{h}^{(0)}(c) \coloneqq c \vect{1} \in \mathbb{C}^{d_c}$ and learnable complex
weights $\matr{W}_c^{(l)}$ and biases $\vect{b}_c^{(l)}$ included in $\vect{\theta}$.
The activation $f_\alpha(x) \coloneqq \alpha x + (1 - \alpha) x^2$, applied
element-wise, blends linear and quadratic terms and represents powers of $c$ up to
degree $2^{L_c}$. Stacking the terminal activations into real coordinates gives
$\vect{\chi}(c) \coloneqq (\Re(\vect{h}^{(L_c)}), \Im(\vect{h}^{(L_c)})) \in
\mathbb{R}^{2 d_c}$.

An MLP with $L_h$ hidden layers of width $d_h$ and sine activations $f(x) \coloneqq
\sin(\omega x)$~\citep{Sitzmann2020} then maps the concatenated representation
$(\vect{u}_n, \ell_n, \vect{c}, \vect{\chi}(c)) \in \mathbb{R}^{p + 2 d_c + 3}$ to the
latent state $\vect{g}_n$ (see \Cref{fig:nn-architecture}b). Sine activations are chosen
to represent the high-frequency boundary structure of the equi-M set. The latent
dimension satisfies $r > p + 1$ (\Cref{tab:ae-parameters}), providing extra degrees of
freedom to linearize the $(p+1)$-dimensional polar observable dynamics. With $r = 48$,
the model replaces the $2d = 400$ real coordinates of the nonlinear
map~\eqref{eq:intro:cqn} by a linear latent state shared across all parameters $c$.

\textbf{Latent affine dynamics}. Latent state propagation follows
the affine recurrence
\begin{equation}
\label{eq:latent-step}
\hat{\vect{g}}_{k + 1} = \matr{A}_{\mathrm{lat}} \hat{\vect{g}}_k + \vect{b}_{\mathrm{lat}},
\end{equation}
with transition matrix $\matr{A}_{\mathrm{lat}} \in \mathbb{R}^{r \times r}$ and offset
$\vect{b}_{\mathrm{lat}} \in \mathbb{R}^r$ shared across all parameters $c \in
\mathbb{C}$. The parameter dependence of each orbit is absorbed entirely into the
encoder initialization $\vect{g}_0 \coloneqq \vect{\varphi}_{\vect{\theta}}(\vect{0},
\ell_0, c)$, where $\ell_0 \coloneqq \log(\epsilon_0)/s$. Similar to the differentiable
least-squares Koopman formulation of~\citet{Morton2018}, the operator
$[\matr{A}_{\mathrm{lat}}, \vect{b}_{\mathrm{lat}}]$ is re-estimated in closed form at
each mini-batch update using the ridge DMDc
solver~\eqref{eq:dmdc-solution} with a fixed unit control, restricted to valid
pre-escape transitions ($0 \le n < N_i$, as in~\Cref{sec:koopman:dmdc}). The closed-form
ridge estimator is differentiable in the latent coordinates, so the encoder weights
$\vect{\theta}$ receive exact gradients through the operator fit. For validation and
evaluation, $[\matr{A}_{\mathrm{lat}}, \vect{b}_{\mathrm{lat}}]$ is computed once in
closed form over the full training split.

\textbf{Decoder architecture}.
Decoded observables $(\hat{\vect{u}}_n, \hat{\ell}_n) \in \mathbb{R}^p \times \mathbb{R}$
are generated via
\begin{equation}
\label{eq:decoder}
(\hat{\vect{u}}_n, \hat{\ell}_n)
= \vect{\psi}_{\mathrm{lin}}(\hat{\vect{g}}_n) + \vect{\psi}_{\mathrm{mlp}}(\hat{\vect{g}}_n),
\end{equation}
where $\vect{\psi}_{\mathrm{lin}}: \mathbb{R}^r \to \mathbb{R}^{p + 1}$ is an affine map
and $\vect{\psi}_{\mathrm{mlp}}: \mathbb{R}^r \to \mathbb{R}^{p + 1}$ is an MLP with
$L_h$ hidden layers of width $d_h$ using sine activations. The predicted direction
$\hat{\vect{u}}_n$ is always normalized to unit norm in the decoder. As constructed, the
linear branch captures the leading affine evolution of $\ell$ and dominant linear modes
of $\vect{u}$, while the MLP accommodates residual coordinate changes. State
trajectories in $\mathbb{C}^d$ are subsequently recovered through the parameter-free
lift~\eqref{eq:recon-state}.

\begin{remark}[Scope of the latent linearization]
\label{rem:latent-linearization}
The complex quadratic family~\eqref{eq:intro:cqn} has no global, exact
finite-dimensional Koopman invariant subspace. A polynomial dictionary of bounded degree
does not close under $\mathcal{K}_c$ (\Cref{sec:koopman:theory}). On the attractor
basin, the Koopman operator has continuous spectrum~\citep{Mezic2005}, the basin
contains periodic orbits of arbitrarily high period~\citep{Milnor2006}, and the coupled
network undergoes topological bifurcations as $c$ ranges over the parameter
plane~\citep{Radulescu2019}. We therefore treat the learned operator
$(\matr{A}_{\mathrm{lat}}, \vect{b}_{\mathrm{lat}})$ as an approximate linearizing
reduced-order model of the pre-escape dynamics shared across parameters $c$ over a
finite horizon~\citep{Otto2019}. Differentiating the autoencoder map $\hat{\vect{F}}_c$
yields
\begin{equation}
\label{eq:ae-jacobian}
D \hat{\vect{F}}_c(\vect{u}, \ell)
    = D\vect{\psi}_{\vect{\phi}}\bigl(\mathcal{L}_{\mathrm{lat}}(\vect{g})\bigr)
    \cdot \matr{A}_{\mathrm{lat}}
    \cdot D_{(\vect{u}, \ell)}\vect{\varphi}_{\vect{\theta}, c}(\vect{u}, \ell),
\end{equation}
where $\vect{g} = \vect{\varphi}_{\vect{\theta}, c}(\vect{u}, \ell)$. The eigenvalues
of $\matr{A}_{\mathrm{lat}}$ define the spectrum of the latent linear operator; this
spectrum is invariant under invertible latent changes of coordinates, although it is
distinct from both $D\hat{\vect{F}}_c$ and the intrinsic state-space Lyapunov
spectrum.
\end{remark}

\subsection{Loss function}
\label{sec:koopman:loss}

As in prior work on Koopman
autoencoders~\citep{Lusch2018,Otto2019,Champion2019}, we optimize the network end-to-end,
combining snapshot reconstruction with a latent-linearity term and a multi-step rollout
term:
\begin{equation}
\label{eq:loss}
\mathcal{L}(\vect{\theta}, \vect{\phi})
=
\gamma_{\mathrm{rec}} \mathcal{L}_{\mathrm{rec}}
+ \gamma_{\mathrm{lin}} \mathcal{L}_{\mathrm{lin}}
+ \gamma_{\mathrm{pre}} \mathcal{L}_{\mathrm{pre}},
\end{equation}
where
\begin{itemize}
\item
\textbf{Reconstruction loss $\mathcal{L}_{\mathrm{rec}}$:} Evaluates the
autoencoder reconstruction across all $K$ trajectories and $N$ time steps ($0 \le n < N$):
\begin{equation}
\label{eq:loss-rec}
\mathcal{L}_{\mathrm{rec}} =
    \frac{1}{K N} \sum_{i=1}^K \sum_{n=0}^{N-1} e\bigl(\vect{u}_{i,n}, \ell_{i,n}; \vect{\psi}_{\vect{\phi}}(\vect{g}_{i,n})\bigr).
\end{equation}

\item
\textbf{Latent linearity loss $\mathcal{L}_{\mathrm{lin}}$:} Enforces that latent embeddings
$\vect{g}_{i,n} = \vect{\varphi}_{\vect{\theta}}(\vect{u}_{i,n}, \ell_{i,n}, c_i)$ advance
linearly across all pre-escape transitions:
\begin{equation}
\label{eq:loss-lin}
\mathcal{L}_{\mathrm{lin}} =
    \frac{1}{M} \sum_{i=1}^K \sum_{n=0}^{N_i - 1} \norm{\mathcal{L}_{\mathrm{lat}}(\vect{g}_{i,n}) - \vect{g}_{i,n+1}}_2^2.
\end{equation}

\item
\textbf{Multi-step prediction loss $\mathcal{L}_{\mathrm{pre}}$:} Enforces
dynamical consistency along a rollout $\hat{\vect{g}}_{i,k} = \mathcal{L}_{\mathrm{lat}}^k(\vect{g}_{i,0})$
initialized from $\vect{g}_{i,0} = \vect{\varphi}_{\vect{\theta}}(\vect{0}, \ell_0, c_i)$
over a prediction horizon $H$:
\begin{equation}
\label{eq:loss-pre}
\mathcal{L}_{\mathrm{pre}} =
    \frac{1}{K H} \sum_{i=1}^K \sum_{k=1}^H e\left(\vect{u}_{i,k}, \ell_{i,k}; \vect{\psi}_{\vect{\phi}}(\hat{\vect{g}}_{i,k})\right).
\end{equation}
\end{itemize}

In $\mathcal{L}_{\mathrm{rec}}$ and $\mathcal{L}_{\mathrm{pre}}$, the error function
$e(\vect{u}, \ell; \hat{\vect{u}}, \hat{\ell})$ compares decoded observables
$(\hat{\vect{u}}, \hat{\ell})$ against ground-truth targets $(\vect{u}, \ell)$
associated with a state $\vect{x}$. Once an orbit escapes ($\norm{\vect{x}}_2 >
R_{\mathrm{esc}}$), its direction is uninformative and any predicted log-norm
$\hat{\ell} \ge \ell_{\mathrm{clip}}$ correctly indicates escape. In this case, a
standard mean squared error on $(\vect{u}, \ell)$ would penalize $\hat{\ell} >
\ell_{\mathrm{clip}}$ and force $\hat{\vect{u}}$ toward $\vect{0}$. Snapshot error is
therefore evaluated using a piecewise penalty:
\begin{equation}
\label{eq:state-error}
e(\vect{u}, \ell; \hat{\vect{u}}, \hat{\ell})
\coloneqq
\begin{cases}
\norm{\vect{u} - \hat{\vect{u}}}_2^2 + (\ell - \hat{\ell})^2, & \text{if } \norm{\vect{x}}_2 \le R_{\mathrm{esc}}, \\
\operatorname{ReLU}(\ell_{\mathrm{clip}} - \hat{\ell})^2, & \text{if } \norm{\vect{x}}_2 > R_{\mathrm{esc}}.
\end{cases}
\end{equation}
For bounded states, \eqref{eq:state-error} penalizes errors in both orientation and
amplitude. For escaped states, it only penalizes predictions that fail to escape, without
penalizing the exact numerical magnitude of diverging orbits.

\subsection{Training}
\label{sec:koopman:training}

Directly minimizing the full loss $\mathcal{L}$~\eqref{eq:loss} from random
initialization is unstable: the polynomial control branch can produce gradients
spanning multiple orders of magnitude, while early multi-step rollout errors favor
collapsed latent embeddings and drive the latent operator to a trivial contraction
($\rho(\matr{A}_{\mathrm{lat}}) \ll 1$). We therefore train the model using a staged
continuation schedule over an increasing sequence of rollout horizons $H$. Combining
autoencoder pre-training from Koopman networks~\citep{Lusch2018,Otto2019} with
progressive horizon curriculum regularization~\citep{Krishnapriyan2021}, training
proceeds through three phases:
\begin{enumerate}
\item
\textbf{Coordinate initialization:} Trains the autoencoder alone ($\gamma_{\mathrm{rec}} = 1,
\gamma_{\mathrm{lin}} = 0, \gamma_{\mathrm{pre}} = 0$) for $N_{\mathrm{epoch}}$
epochs to establish a well-conditioned coordinate mapping.

\item
\textbf{One-step alignment:} Activates the differentiable ridge DMDc operator and the
linearity loss ($\gamma_{\mathrm{rec}} = 1, \gamma_{\mathrm{lin}} = 1,
\gamma_{\mathrm{pre}} = 0$) for $N_{\mathrm{epoch}}$ epochs.

\item
\textbf{Horizon continuation:} Progressively introduces multi-step rollouts
($\gamma_{\mathrm{rec}} = \gamma_{\mathrm{lin}} = \gamma_{\mathrm{pre}} = 1$) across
increasing horizons $H$ with $N_{\mathrm{epoch}}$ epochs each.
\end{enumerate}

At each stage transition, the Adam optimizer is reinitialized with a cosine annealing
schedule, and gradient norms are clipped throughout training. Complete training and
architectural hyperparameters are summarized in~\Cref{tab:ae-parameters}. The resulting
autoencoder yields both a linear operator $\matr{A}_{\mathrm{lat}}$ and a nonlinear
reduced-order model of the orbit dynamics across the parameter plane.

\section{Results}
\label{sec:results}

We now test which connectome properties are retained by equi-M geometry and by the
Koopman autoencoder of~\Cref{sec:koopman}, using connectomes from the HCP S1200 release.
We first verify that the autoencoder reproduces the orbits and equi-M sets accurately,
and then test whether each feature family predicts imaging modality, cognitive task, and
subject identity on held-out connectomes.

\subsection{Connectome dataset}
\label{sec:features:hcp}

The benchmark uses the 48-subject subsample of the HCP S1200
Q4 release~\citep{VanEssen2013} analyzed by \citet{Radulescu2025}. As in that study, the
subjects were selected from a single imaging batch, keeping the scanner protocol and
software version fixed. All connectomes are parcellated into $d = 200$ cortical regions
with the Schaefer atlas~\citep{Schaefer2018}. The structural and functional matrices
share the same region and subject ordering. The benchmark comprises 384 connectomes:
48 structural and $48 \times 7 = 336$ functional. Although the sample size is modest,
this subset is adequate for multivariate decoding: on the same HCP S1200 release,
\citet{Hannum2023} reported that task-decoding classifiers maintain nearly $80\%$
accuracy when trained on $80$ scans from five subjects ($16$ scans per subject),
compared with $336$ functional connectomes from $48$ subjects here.

\textbf{Structural connectomes.}
Structural connectomes were reconstructed from diffusion-weighted MRI using generalized
q-sampling imaging. Deterministic fiber tracking was performed in DSI Studio with a
modified fiber assignment by continuous tracking (FACT) algorithm ($250{,}000$
streamlines, $50^\circ$ angular threshold,
$1.25$~mm step size, and streamline lengths of $10$--$400$~mm; see \citet{Radulescu2025}
for full tracking parameters). Streamline counts between regions $i$ and $j$ were
divided by the combined region volumes, followed by division by the largest
entry in the matrix, which rescales the corresponding equi-M set
via~\Cref{prop:symmetry-scaling}. This yields symmetric nonnegative matrices $\matr{A}$
with entries in $[0, 1]$ and zero diagonal.

\textbf{Functional connectomes.}
We use seven functional conditions per subject: resting-state fMRI and
six cognitive task conditions (emotion, gambling, language, relational, social,
and working memory~\citep{Barch2013}). All functional
datasets follow the HCP minimal preprocessing pipeline~\citep{Glasser2013}. The global
signal, white matter, and cerebrospinal fluid signals were regressed out, regional BOLD
time series were parcellated with the Schaefer atlas, and pairwise Pearson correlations
gave signed symmetric matrices $\matr{A}$ with entries in $[-1, 1]$. We force a zero
diagonal to remove unit self-correlations. We use the precomputed matrices
from~\citet{Radulescu2025}. Because scan durations and run-pooling details are not
reported there, condition-dependent differences in correlation estimation noise cannot be
excluded.

\textbf{Feature families.} We compare nine feature families spanning graph measures,
planar fractal geometry, and reduced-order dynamical models (\Cref{tab:features}).
Families~A--D (connectivity, eigenspectrum, and graph measures) serve as baselines for
evaluating the equi-M geometric (Families~E--G) and dynamical (Families~H--I)
descriptors. A two-dimensional matrix-scale baseline, comprising $\|\matr{A}\|_F$ and
$\rho(\matr{A})$, additionally controls for global coupling strength
(\Cref{sec:results:stage1}). Full feature definitions and extraction hyperparameters are detailed
in~\ref{app:features}.

\begin{table*}[htbp]
\centering
\small
\caption{Feature families and their dimensionality for a single connectome ($d = 200$).}
\label{tab:features}
\begin{tabular}{@{}p{0.30\textwidth}r p{0.55\textwidth}@{}}
\toprule
\textbf{Family} & \textbf{Size} & \textbf{Description} \\
\midrule
A. Connectome matrix & 19{,}900 & Strictly lower-triangular entries of $\matr{A}$ \\
B. Eigenspectrum & 200 & Real eigenvalues of $\matr{A}$ \\
C. Global graph measures & 24 & Network-level measures~\citep{Radulescu2025} \\
D. Local graph measures & 3{,}600 & Six node-level graph measures \\
E. Raw fractal image & 1{,}024 & Downsampled $32 \times 32$ equi-M set image \\
F. Fourier geometry & 20 & Boundary Fourier modes of the equi-M set \\
G. Landmark geometry & 11 & Planar shape descriptors \\
H. DMDc & 400 & DMDc mode strengths and eigenvalue moduli \\
I. Koopman autoencoder & 211 & Latent, sensitivity, and terminal descriptors \\
\bottomrule
\end{tabular}
\end{table*}

\subsection{Autoencoder reconstruction}
\label{sec:results:reconstruction}

Before using its features, we verify that the Koopman autoencoder
from~\Cref{sec:koopman:autoencoder} reproduces the orbits and equi-M sets. The tests below use a single connectome, namely the
second emotion connectome from~\Cref{fig:fractals} (subject~\texttt{45}). The parameters
from~\Cref{tab:ae-parameters} are used throughout, but increase $N_{\mathrm{epoch}}$ to
$200$ to better illustrate convergence.

\subsubsection{Training errors}
\label{sec:results:training}

\begin{figure*}[htbp]
\centering
\begin{subfigure}{0.32\textwidth}
\centering
\includegraphics[width=0.99\textwidth]{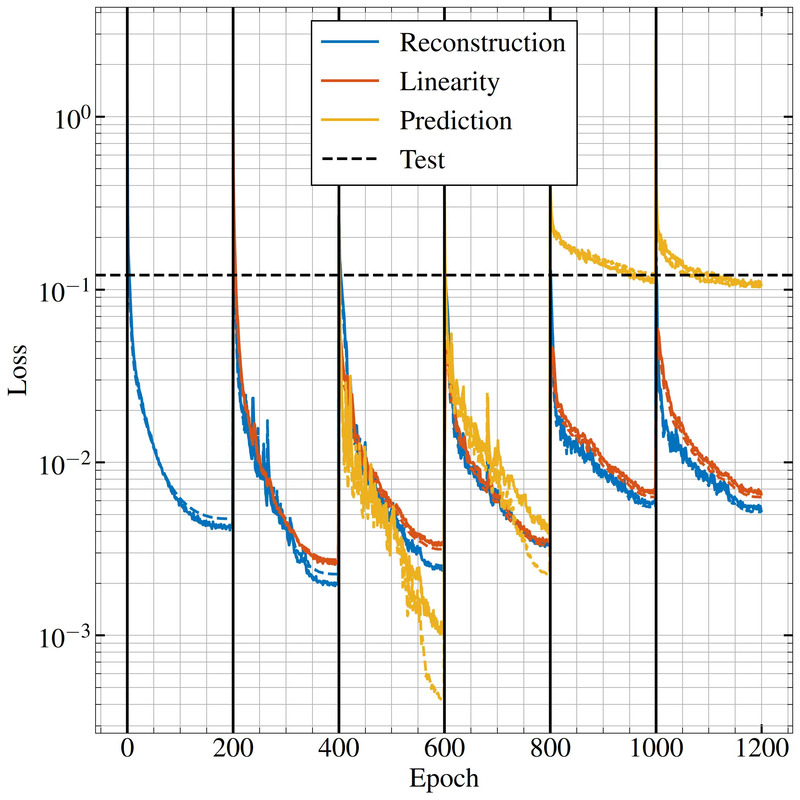}
\caption{Loss terms.}
\label{fig:ae-dmd-training-loss}
\end{subfigure}%
\hfill
\begin{subfigure}{0.32\textwidth}
\centering
\includegraphics[width=0.99\textwidth]{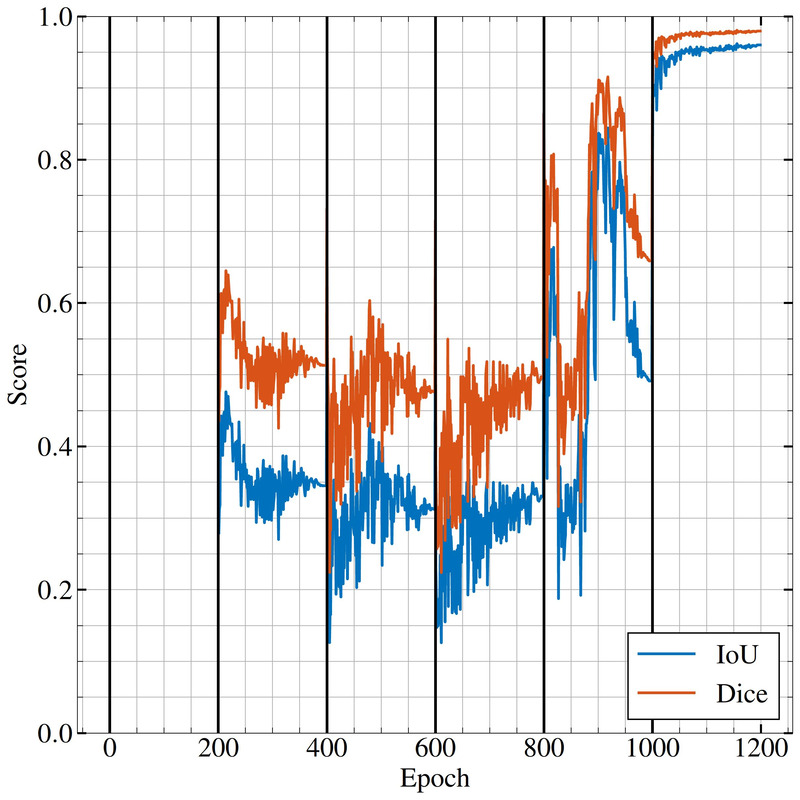}
\caption{IoU and Dice scores.}
\label{fig:ae-dmd-training-iou}
\end{subfigure}%
\hfill
\begin{subfigure}{0.32\textwidth}
\centering
\includegraphics[width=0.99\textwidth]{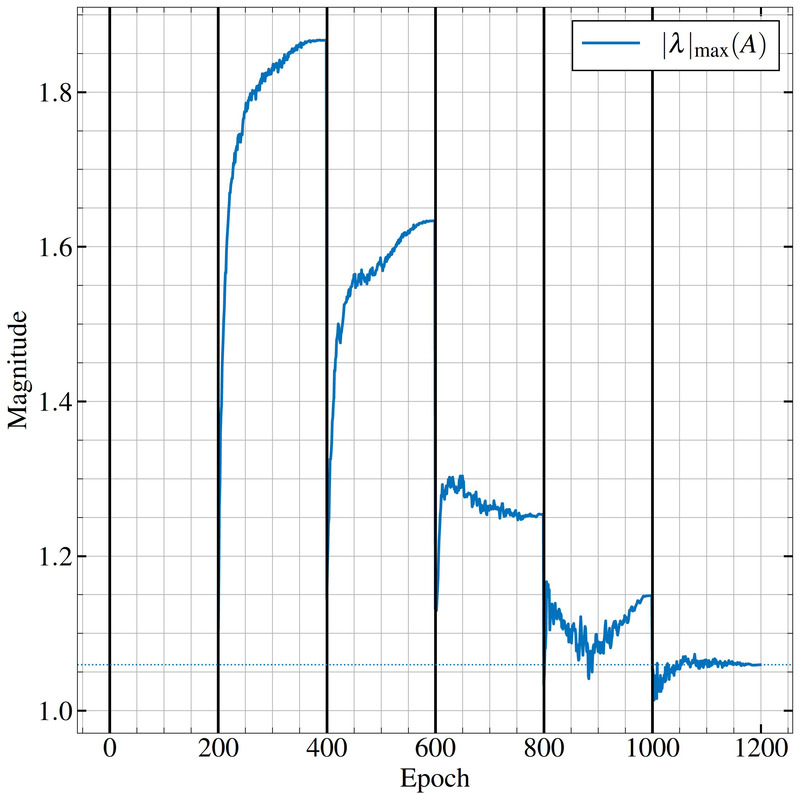}
\caption{Spectral radius.}
\label{fig:ae-dmd-training-lambda}
\end{subfigure}

\caption{Training diagnostics for a representative functional connectome (\texttt{45})
trained using parameters from~\Cref{tab:ae-parameters} and $N_{\mathrm{epoch}} = 200$.
Solid vertical lines mark stage boundaries (see~\Cref{sec:koopman:training}). In~(a),
solid and dashed curves denote training and validation losses, respectively, and the
horizontal dashed line marks the final held-out total test loss $\mathcal{L}$.}
\label{fig:ae-dmd-training}
\end{figure*}

\Cref{fig:ae-dmd-training} shows the training diagnostics on subject~\texttt{45}.
Across the six curriculum
stages (\Cref{fig:ae-dmd-training-loss}), the reconstruction loss remains the smallest
term, whereas the prediction loss increases with the rollout horizon $H$. Simultaneously,
boundary recovery at the final time step improves as the horizon expands, with the
intersection-over-union (IoU) and Dice scores between the predicted and ground-truth
non-escaping parameter masks at step $N = 32$ rising sharply at $H = 8$ and
$H = 31$ (\Cref{fig:ae-dmd-training-iou}). In~\Cref{fig:ae-dmd-training-lambda}, the
spectral radius $\rho(\matr{A}_{\mathrm{lat}})$ decreases from $\approx 1.85$ after
single-step linearity training to $\approx 1.04$ under the final rollout objective,
indicating that multi-step curriculum supervision suppresses expansive latent modes.

\begin{figure*}[htbp]
\centering
\begin{subfigure}{0.5\textwidth}
\centering
\includegraphics[width=0.85\textwidth]{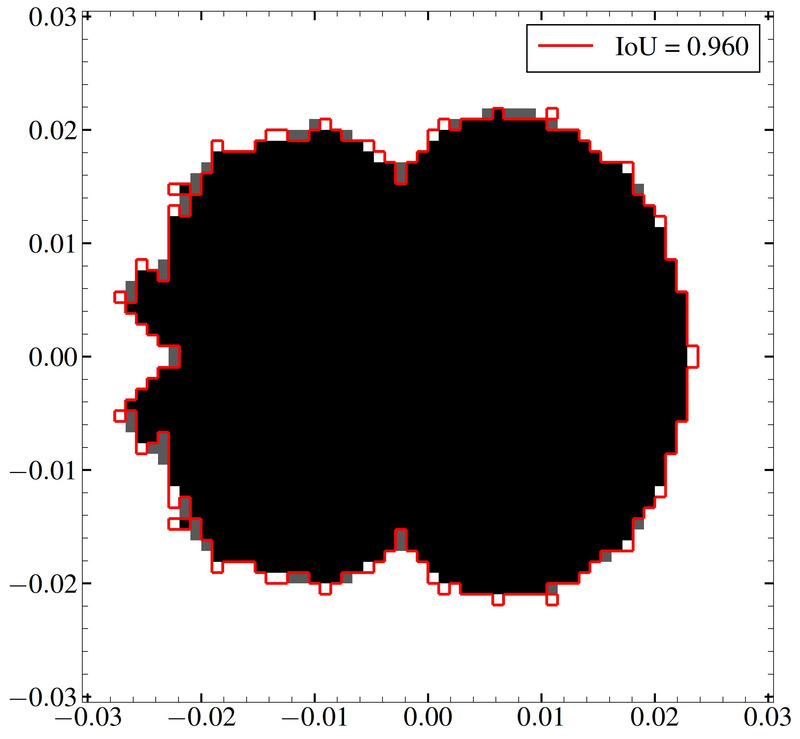}
\caption{$64 \times 64$ (train).}
\end{subfigure}%
\hfill
\begin{subfigure}{0.5\textwidth}
\centering
\includegraphics[width=0.85\textwidth]{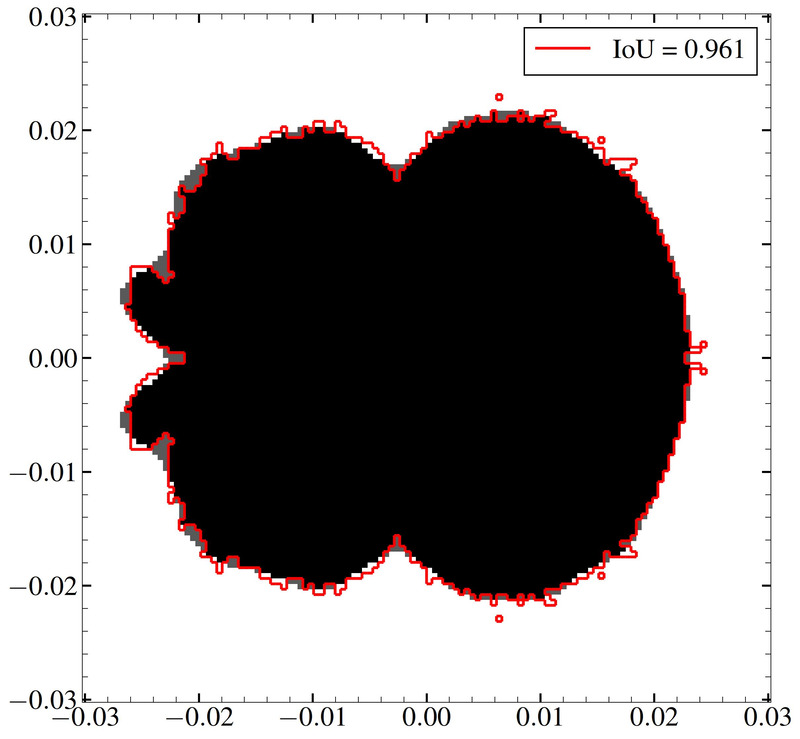}
\caption{$128 \times 128$.}
\end{subfigure}%

\begin{subfigure}{0.5\textwidth}
\centering
\includegraphics[width=0.85\textwidth]{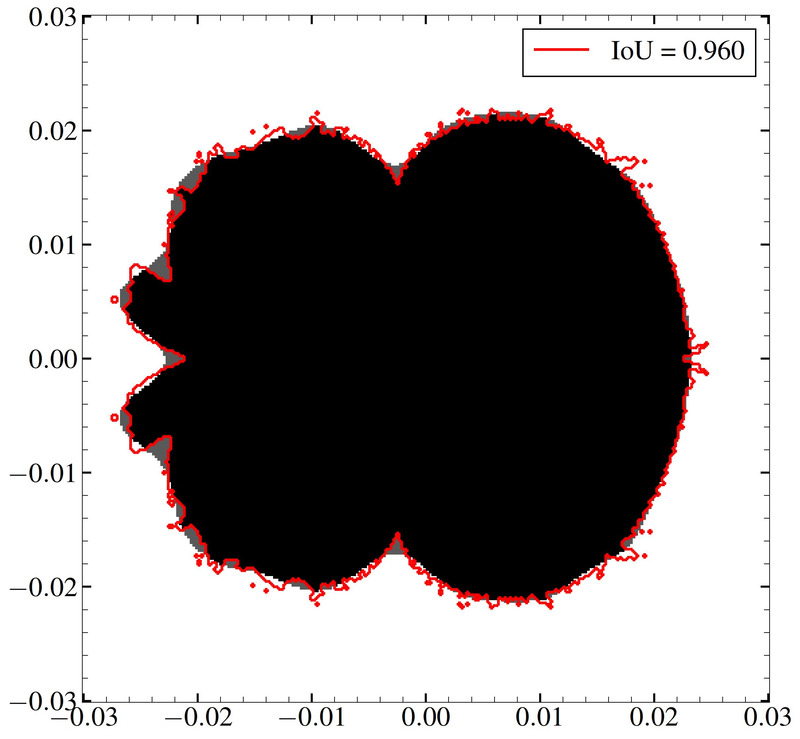}
\caption{$256 \times 256$.}
\end{subfigure}%
\hfill
\begin{subfigure}{0.5\textwidth}
\centering
\includegraphics[width=0.85\textwidth]{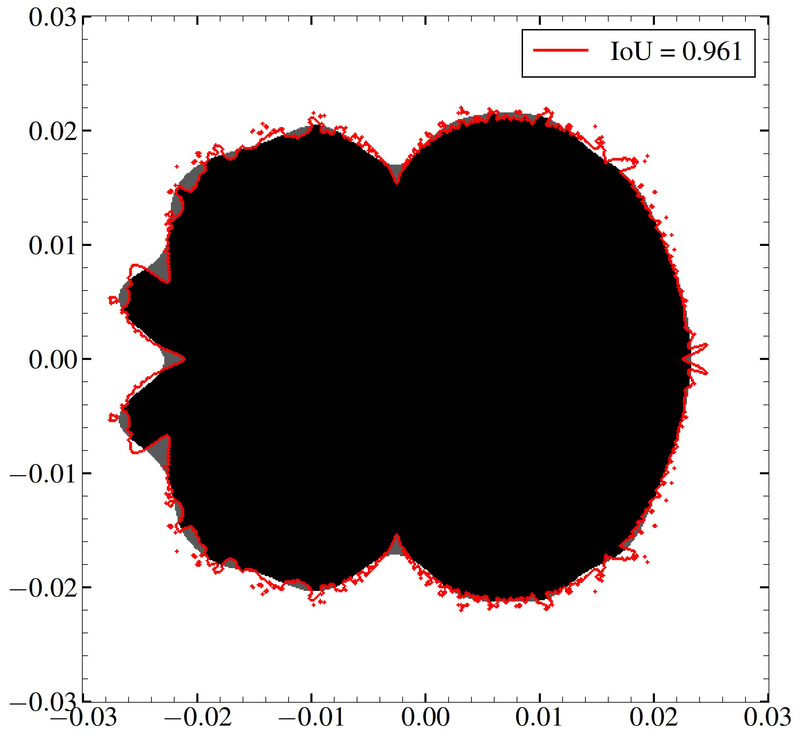}
\caption{$512 \times 512$.}
\end{subfigure}

\caption{Multi-resolution reconstruction for the representative connectome from
\Cref{fig:ae-dmd-training}. The model is trained at $64 \times 64$ resolution and
evaluated without retraining on $128 \times 128$, $256 \times 256$, and $512 \times 512$
grids. Shaded regions show predicted non-escaping points, and red contours denote the
ground-truth equi-M boundary at that resolution.}
\label{fig:ae-dmd-multiresolution}
\end{figure*}

Because the encoder accepts the control $c \in \mathbb{C}$ as a continuous input, a
model trained at $64 \times 64$ resolution can be evaluated on finer grids without
retraining. \Cref{fig:ae-dmd-multiresolution} shows that IoU remains stable across both
the training grid and unseen finer grids at $\approx 0.95$, with discrepancies confined
to fine boundary filaments. By contrast, a linear DMDc reconstruction
(\Cref{sec:koopman:dmdc}) cannot localize the equi-M boundary, because its linear
rollout gives a predicted equi-M set at the scale of $R_{\mathrm{esc}}$, outside the
parameter bounding boxes.

\begin{table*}[htbp]
\centering
\small
\caption{Koopman autoencoder reconstruction metrics across structural connectomes and
the seven functional conditions (mean $\pm$ standard deviation over subjects).
Underlined values mark the best result per column (highest IoU, lowest losses).}
\label{tab:ae-dmd-dataset-errors}
\begin{tabular}{@{}lrrrrr@{}}
\toprule
& \textbf{IoU} & \textbf{Train} & \textbf{Validation} & \textbf{Test} & \textbf{$\rho(\matr{A}_{\mathrm{lat}})$} \\
 & & ($\times 10^{-1}$) & ($\times 10^{-1}$) & ($\times 10^{-1}$) & \\
\midrule
Emotion & $0.917 \pm 0.029$ & $1.33 \pm 0.16$ & $1.38 \pm 0.16$ & $1.36 \pm 0.15$ & $1.052 \pm 0.017$ \\
Gambling & $0.914 \pm 0.030$ & $1.25 \pm 0.20$ & $1.33 \pm 0.20$ & $1.34 \pm 0.20$ & $1.049 \pm 0.014$ \\
Language & $0.910 \pm 0.044$ & $1.19 \pm 0.26$ & $1.29 \pm 0.25$ & $1.27 \pm 0.28$ & $1.055 \pm 0.015$ \\
Relational & $0.893 \pm 0.036$ & $1.00 \pm 0.36$ & $1.08 \pm 0.38$ & $1.07 \pm 0.35$ & $1.059 \pm 0.016$ \\
Resting state & \underline{$0.920 \pm 0.027$} & $1.23 \pm 0.19$ & $1.34 \pm 0.19$ & $1.31 \pm 0.19$ & $1.052 \pm 0.016$ \\
Social & $0.898 \pm 0.042$ & $1.03 \pm 0.32$ & $1.11 \pm 0.33$ & $1.10 \pm 0.32$ & $1.058 \pm 0.018$ \\
Structural & $0.796 \pm 0.034$ & \underline{$0.26 \pm 0.13$} & \underline{$0.26 \pm 0.11$} & \underline{$0.26 \pm 0.14$} & $1.016 \pm 0.011$ \\
WM & $0.911 \pm 0.042$ & $1.24 \pm 0.25$ & $1.32 \pm 0.26$ & $1.30 \pm 0.26$ & $1.056 \pm 0.014$ \\
\bottomrule
\end{tabular}
\end{table*}

Across the full dataset, functional conditions achieve mean IoU $\approx 0.9$, test
losses $\approx 10^{-1}$, and spectral radii $\rho(\matr{A}_{\mathrm{lat}}) \approx
1.05$, as shown in~\Cref{tab:ae-dmd-dataset-errors}. Structural connectomes exhibit
lower test loss and a spectral radius closer to unity, but a lower mean IoU. The lower
mean IoU occurs because the bounded set for many structural connectomes occupies a
smaller region of the grid, which increases sensitivity to boundary error.

\subsubsection{Latent linearity}
\label{sec:results:rollout}

\begin{figure*}[htbp]
\centering
\begin{subfigure}{0.48\textwidth}
\centering
\includegraphics[width=0.99\textwidth]{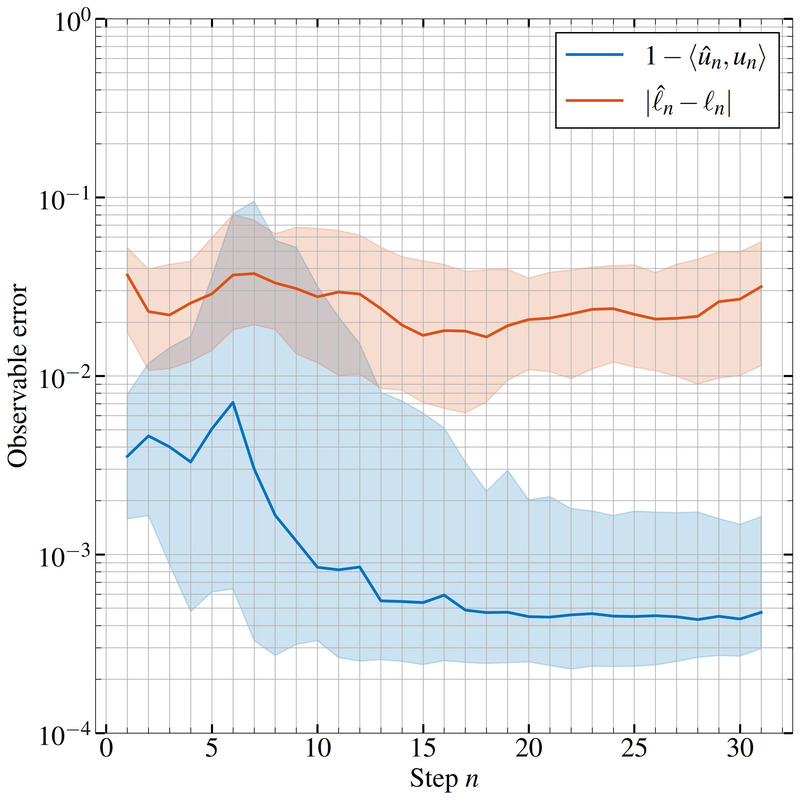}
\caption{Observable errors.}
\label{fig:ae-dmd-rollout-obs}
\end{subfigure}%
\hfill
\begin{subfigure}{0.48\textwidth}
\centering
\includegraphics[width=0.99\textwidth]{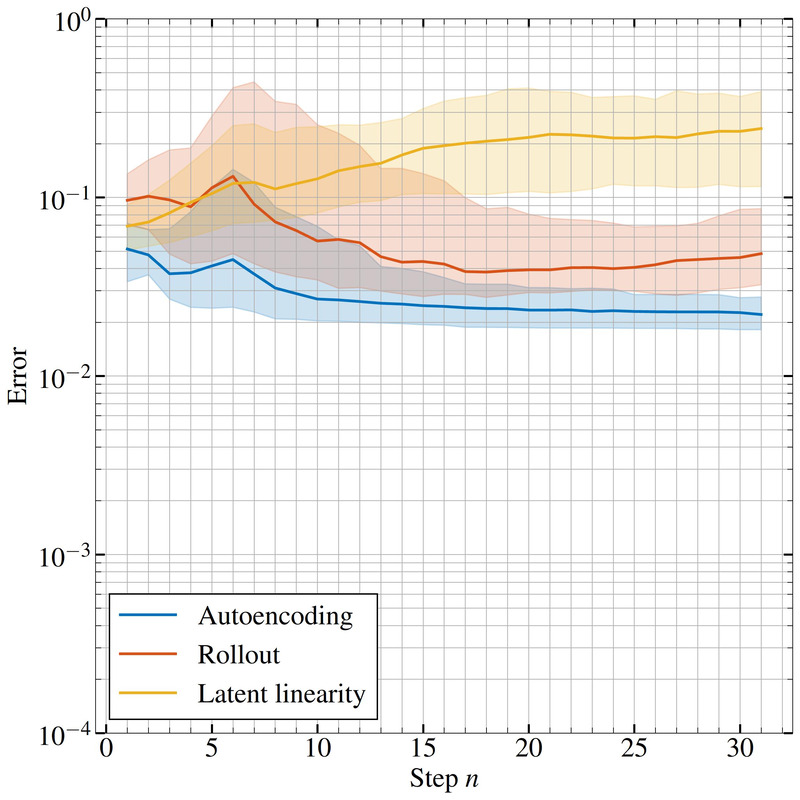}
\caption{Autoencoding errors.}
\label{fig:ae-dmd-rollout-lin}
\end{subfigure}

\caption{Held-out encode-once rollout diagnostics over $N = 32$ steps for the
representative connectome from \Cref{fig:ae-dmd-training}. Curves and shaded bands show
the median and interquartile range (25th--75th percentiles) over
pre-escape trajectories at step $N$.}
\label{fig:ae-dmd-rollout}
\end{figure*}

To assess multi-step stability on held-out parameter points $c$, we evaluate the rollout
$\hat{\vect{g}}_n = \mathcal{L}_{\mathrm{lat}}^n(\vect{g}_0)$ and its decoded
observables $(\hat{\vect{u}}_n, \hat{\ell}_n) = \vect{\psi}_{\vect{\phi}}(\hat{\vect{g}}_n)$.
In observable space, we measure the cosine direction error and the log-norm error:
\begin{equation}
E_{\mathrm{dir}}(n) \coloneqq 1 - \langle \hat{\vect{u}}_n, \vect{u}_n \rangle,
\qquad
E_{\mathrm{norm}}(n) \coloneqq |\hat{\ell}_n - \ell_n|,
\end{equation}
where $(\vect{u}_n, \ell_n)$ are the true polar observables.
In~\Cref{fig:ae-dmd-rollout-obs}, both observable errors remain bounded over the full
horizon. The median direction error $E_{\mathrm{dir}}(n)$ settles near $10^{-3}$,
while the median log-norm error $E_{\mathrm{norm}}(n)$ remains around $10^{-2}$
without exponential growth or over-damping. These bounded errors confirm that the
predicted spatial direction tracks the true POD projection and that the latent operator
is stable.

We also examine the reconstruction capacity of the autoencoder and compare it to the
linearity error. For this, we define the following errors
\begin{equation}
\begin{aligned}
E_{\mathrm{ae}}(n) &
    \coloneqq \norm{\vect{\psi}_{\vect{\phi}}(\vect{g}_n) - (\vect{u}_n, \ell_n)}_2, \\
E_{\mathrm{rollout}}(n) &
    \coloneqq \norm{(\hat{\vect{u}}_n, \hat{\ell}_n) - (\vect{u}_n, \ell_n)}_2, \\
E_{\mathrm{linear}}(n) &
    \coloneqq \frac{\norm{\hat{\vect{g}}_n - \vect{g}_n}_2}{\norm{\vect{g}_n}_2}
\end{aligned}
\end{equation}
where $\vect{g}_n = \vect{\varphi}_{\vect{\theta}}(\vect{u}_n, \ell_n, c)$ is the
directly encoded latent state at step $n$. In~\Cref{fig:ae-dmd-rollout-lin}, the rollout
error $E_{\mathrm{rollout}}(n)$ remains within $2.5$ times of the autoencoding error
$E_{\mathrm{ae}}(n)$ rather than compounding across iterations. Likewise, the relative
latent linearity error $E_{\mathrm{linear}}(n)$ rises initially and plateaus near
$10^{-2}$. Together with the consistent dataset-wide test losses and near-unit spectral
radii in \Cref{tab:ae-dmd-dataset-errors}, these bounded rollout errors indicate that
the downstream classification limits in~\Cref{sec:results:classification} are not
attributable to rollout instability.

\subsection{Feature evaluation and classification}
\label{sec:results:classification}

The nine feature families of~\Cref{tab:features} are used to test which connectome
properties the equi-M geometry and its dynamics encode, following \Cref{sec:cqn} and
\citet{Radulescu2025}. For each family, the features are constructed using the
parameters described in~\ref{app:features}.

For task classification and regression, we use $5$-fold cross-validation repeated $5$
times, with subjects as groups so that all scans of a given subject remain in the same
fold. Subject fingerprinting uses standard leave-one-condition-out cross-validation to
determine classification. Within each fold, every feature is $z$-scored using
training-fold statistics only. Following~\citet{Hannum2023}, we use two classifiers that
achieved the highest mean accuracy in functional-connectome fingerprinting and
task decoding:
\begin{itemize}[leftmargin=*,nosep]
\item
A linear discriminant analysis (LDA) classifier based on the generalized
singular value decomposition~\citep{Howland2004}.

\item
An MLP with a single hidden layer of $100$ ReLU units,
trained with the Adam optimizer (initial learning rate $10^{-2}$, $L_2$ penalty
$1.0$, $400$ epochs), with hyperparameters held fixed across all feature families.
\end{itemize}

\subsubsection{Structural versus functional separation}
\label{sec:results:stage1}

We first test whether the feature families of~\Cref{tab:features} separate structural
($n = 48$) from functional ($n = 48 \times 7 = 336$) connectomes, extending the
group-level statistical comparisons of~\citet{Radulescu2025} to subject-disjoint
multivariate decoding. Because structural and functional matrices undergo different
normalizations, their global matrix scales span non-overlapping ranges. By
\Cref{prop:symmetry-scaling}, rescaling $\matr{A}$ by $\alpha$ rescales
$\mathcal{E}(\matr{A})$ by $\alpha^{-2}$, so any modality difference in matrix scale
propagates directly to size-dependent geometric features (Families~E and~G) and
unnormalized dynamical descriptors (Families~H and~I). To diagnose this confound, we
augment the feature families with a two-dimensional matrix scale baseline comprising the
Frobenius norm $\|\matr{A}\|_F$ and spectral radius $\rho(\matr{A})$. This allows
comparing scale- and translation-invariant Fourier descriptors (Family~F) with the
scale-dependent features. Because the functional set is seven times larger than the
structural set, classification performance is reported as balanced accuracy (chance:
$0.500$).

\begin{table*}[htbp]
\centering
\caption{Cross-validated binary classification (structural versus functional) across the
feature families of~\Cref{tab:features} and the two-dimensional matrix scale baseline.
Shown: mean balanced accuracy $\pm$ standard deviation. Underlined values mark the
lowest accuracy in each classifier column.}
\label{tab:modality}
\begin{tabular}{@{}lrrr@{}}
\toprule
\textbf{Feature family} & \textbf{Size} & \textbf{LDA} & \textbf{MLP} \\
\midrule
Matrix scale & 2 & $1.000 \pm 0.000$ & $1.000 \pm 0.000$ \\
\midrule
A. Connectome matrix & 19,900 & $1.000 \pm 0.000$ & $\underline{0.961 \pm 0.023}$ \\
B. Eigenspectrum & 200 & $1.000 \pm 0.000$ & $0.999 \pm 0.003$ \\
C. Global graph measures & 24 & $1.000 \pm 0.000$ & $1.000 \pm 0.000$ \\
D. Local graph measures & 3,600 & $1.000 \pm 0.000$ & $0.999 \pm 0.003$ \\
\midrule
E. Raw fractal image & 1,024 & $0.988 \pm 0.021$ & $0.994 \pm 0.022$ \\
F. Fourier geometry & 20 & $0.988 \pm 0.011$ & $0.990 \pm 0.015$ \\
G. Landmark geometry & 11 & $0.986 \pm 0.033$ & $1.000 \pm 0.000$ \\
H. DMDc & 400 & $\underline{0.822 \pm 0.077}$ & $0.991 \pm 0.019$ \\
I. Koopman autoencoder & 211 & $0.993 \pm 0.021$ & $0.998 \pm 0.010$ \\
\midrule
Chance & -- & $0.500$ & $0.500$ \\
\bottomrule
\end{tabular}
\end{table*}

As shown in~\Cref{tab:modality}, every feature family separates the two modalities well
above chance under both classifiers. The lowest scores reflect classifier-specific
effects: DMDc (Family~H) attains the lowest accuracy under LDA and improves under the
MLP, which is consistent with nonlinear separability, whereas the raw connectome matrix
(Family~A) drops slightly under the fixed $L_2$-regularized MLP, possibly because of its
high dimensionality.
At the same time, the two-dimensional scale baseline achieves perfect separation under
both classifiers, showing that global matrix scale alone suffices. Because of this,
\Cref{tab:modality} cannot rank the scale-dependent descriptors or isolate topological
and dynamical sensitivity from preprocessing-induced scale differences.

Only scale-invariant features exclude global rescaling as the carrier of modality
separation. Under the scaling law~\eqref{eq:scaling-law}, uniform rescaling changes the
size of $\mathcal{E}(\matr{A})$ without altering its shape, so the normalized boundary
Fourier descriptors (Family~F) are invariant to per-matrix scalar normalization. Family~F
nonetheless separates structural and functional connectomes well above chance
(\Cref{tab:modality}). Equi-M contour shape therefore carries modality information
independent of global matrix scale, reflecting non-scalar differences such as edge sign
and sparsity between structural and functional connectomes. This confirms the
group-level findings of~\citet{Radulescu2025} under subject-disjoint decoding:
scale-invariant boundary geometry distinguishes the two modalities even after removing
global scale.

\begin{figure*}[htbp]
\centering
\begin{subfigure}[b]{0.48\textwidth}
\centering
\includegraphics[width=\textwidth]{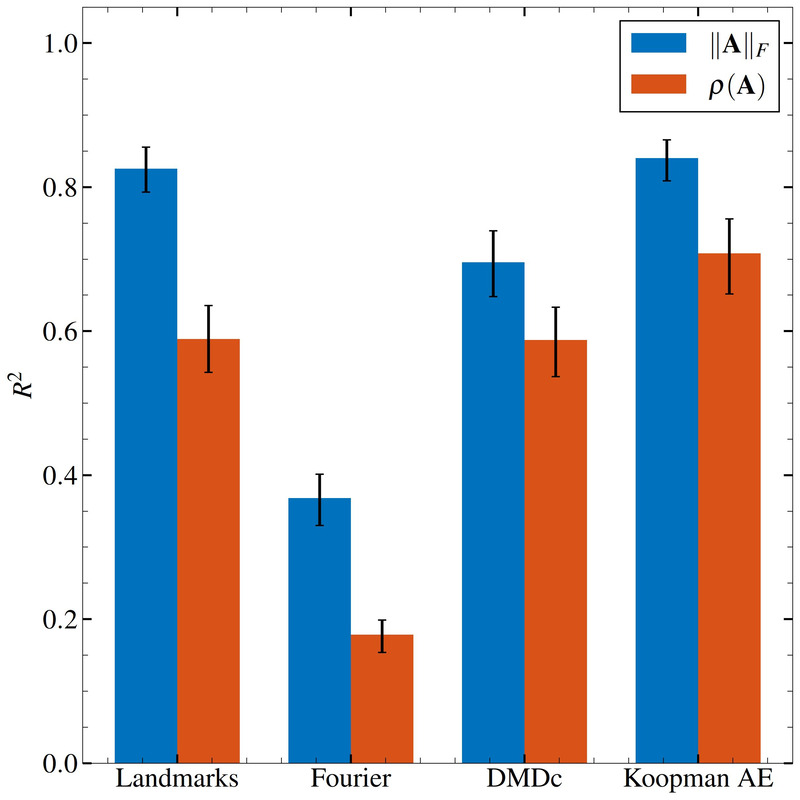}
\caption{Held-out $R^2$ by feature family.}
\label{fig:stage1-scale-regression-r2}
\end{subfigure}%
\hfill
\begin{subfigure}[b]{0.48\textwidth}
\centering
\includegraphics[width=\textwidth]{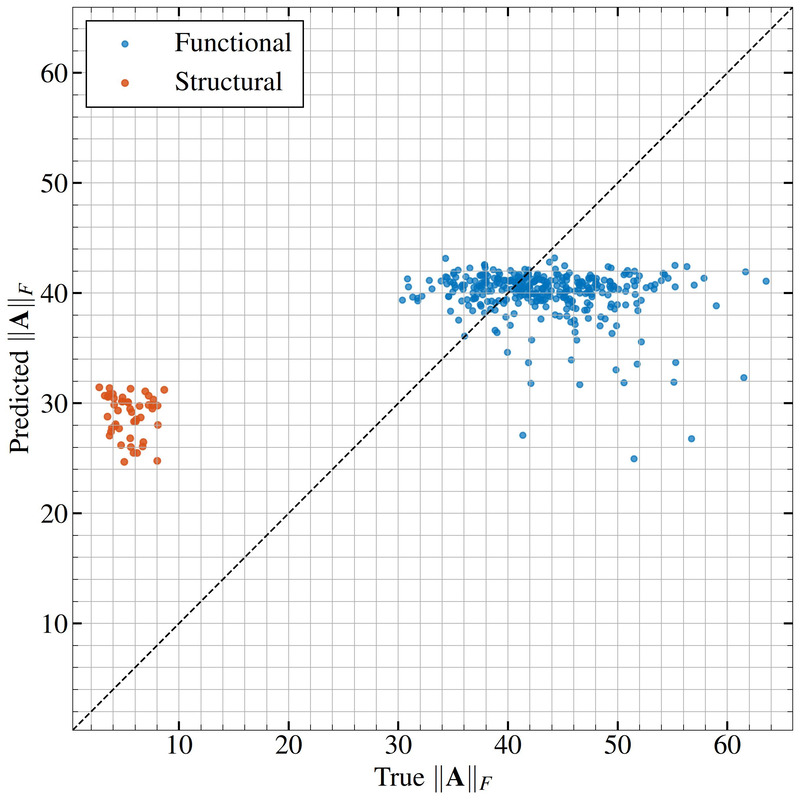}
\caption{Predicted $\|\matr{A}\|_F$ using Fourier descriptors.}
\label{fig:stage1-scale-regression-scatter}
\end{subfigure}
\caption{Cross-validated ridge regression predicting global matrix scale from the
geometric features (Families~F--G) and the dynamic features (Families~H--I). (a) $R^2$
score, with error bars indicating $95\%$ confidence intervals. (b) Predicted versus true
$\|\matr{A}\|_F$ values per connectome.}
\label{fig:stage1-scale-regression}
\end{figure*}

We clarify how modality separation interacts with matrix scale using a cross-validated
ridge regression that predicts $\|\matr{A}\|_F$ and $\rho(\matr{A})$ from the geometric
and dynamical descriptors (Families~F--I). All four families attain positive held-out
$R^2$, as shown in~\Cref{fig:stage1-scale-regression-r2}.
In~\Cref{fig:stage1-scale-regression-scatter}, we can see that the Fourier-predicted
$\|\matr{A}\|_F$ values split into two vertically separated modality clusters and do not
follow the identity diagonal within either modality. This confirms that Fourier
descriptors do not track continuous within-modality scale. Their nonzero $R^2$ score
arises because modality-level differences in contour shape align with the
between-modality shift in matrix scale. Evaluating task decoding and subject
fingerprinting strictly within the functional connectomes (\Cref{sec:results:stage2})
eliminates this modality and scale gap so all feature families can be compared on
within-modality connectomes.

\subsubsection{Task decoding and fingerprinting}
\label{sec:results:stage2}

To eliminate the modality and scale gap shown in the previous experiment, we evaluate
task decoding and subject fingerprinting exclusively on the functional connectomes across
the nine feature families of~\Cref{tab:features}.

First, task decoding tests whether the features distinguish resting
state and the six cognitive tasks under the same cross-validation protocol as in the
previous experiment. Second, subject fingerprinting is evaluated via leave-one-condition-out
cross-validation~\citep{Hannum2023} using the same two classifiers (LDA and MLP). In each
of the seven folds, features are $z$-scored using the six training conditions and the
classifier is trained to identify the $48$ subjects. As before, the connectivity
matrices, eigenspectrum, and graph measures (Families~A--D) establish how much task and
subject information is present directly in the functional networks. The raw fractal
image (Family~E) separates information lost in forming the planar equi-M map from
information lost during contour and dynamical feature extraction, while the Fourier
descriptors (Family~F) and landmark geometry (Family~G) distinguish scale-invariant
shape from planar size within the functional modality. We report balanced accuracy and
subject-level bootstrap $95\%$ confidence intervals to check whether classification
exceeds chance.

\begin{table*}[htbp]
\centering
\caption{Cross-validated task decoding and subject fingerprinting across the nine
feature families of~\Cref{tab:features} evaluated on functional connectomes. Shown: mean
balanced accuracy $\pm$ standard deviation (first row) and $95\%$ confidence intervals
(second row). Underlined values mark accuracies whose $95\%$ confidence interval
includes chance.}
\label{tab:classification}
\footnotesize
\setlength{\tabcolsep}{4pt}
\begin{tabular}{@{}lrrrrr@{}}
\toprule
& & \multicolumn{2}{c}{\textbf{Task Decoding}} & \multicolumn{2}{c}{\textbf{Fingerprinting}} \\
\cmidrule(lr){3-4} \cmidrule(lr){5-6}
\textbf{Feature family} & \textbf{Size} & \textbf{LDA} & \textbf{MLP} & \textbf{LDA} & \textbf{MLP} \\
\midrule
Matrix scale & 2 & $0.242 \pm 0.040$ & $0.265 \pm 0.043$ & $\underline{0.030 \pm 0.019}$ & $\underline{0.030 \pm 0.025}$ \\
& & $[0.205, 0.279]$ & $[0.232, 0.296]$ & $[0.012, 0.051]$ & $[0.009, 0.054]$ \\
\midrule
A. Connectome matrix & 19,900 & $0.957 \pm 0.024$ & $0.953 \pm 0.028$ & $1.000 \pm 0.000$ & $0.979 \pm 0.051$ \\
& & $[0.930, 0.979]$ & $[0.926, 0.976]$ & $[1.000, 1.000]$ & $[0.964, 0.991]$ \\
\addlinespace[2pt]
B. Eigenspectrum & 200 & $0.370 \pm 0.062$ & $0.938 \pm 0.039$ & $\underline{0.015 \pm 0.015}$ & $\underline{0.042 \pm 0.029}$ \\
& & $[0.336, 0.400]$ & $[0.915, 0.959]$ & $[0.003, 0.033]$ & $[0.018, 0.065]$ \\
\addlinespace[2pt]
C. Global graph measures & 24 & $0.621 \pm 0.044$ & $0.554 \pm 0.044$ & $0.083 \pm 0.037$ & $0.054 \pm 0.019$ \\
& & $[0.576, 0.661]$ & $[0.505, 0.596]$ & $[0.051, 0.119]$ & $[0.027, 0.083]$ \\
\addlinespace[2pt]
D. Local graph measures & 3,600 & $0.901 \pm 0.041$ & $0.907 \pm 0.043$ & $0.723 \pm 0.256$ & $0.497 \pm 0.178$ \\
& & $[0.858, 0.932]$ & $[0.864, 0.939]$ & $[0.670, 0.771]$ & $[0.437, 0.551]$ \\
\midrule
E. Raw fractal image & 1,024 & $\underline{0.153 \pm 0.046}$ & $0.305 \pm 0.051$ & $\underline{0.018 \pm 0.028}$ & $\underline{0.036 \pm 0.027}$ \\
& & $[0.135, 0.174]$ & $[0.263, 0.349]$ & $[0.006, 0.033]$ & $[0.021, 0.057]$ \\
\addlinespace[2pt]
F. Fourier geometry & 20 & $0.199 \pm 0.043$ & $0.217 \pm 0.046$ & $\underline{0.039 \pm 0.023}$ & $\underline{0.033 \pm 0.025}$ \\
& & $[0.164, 0.236]$ & $[0.179, 0.258]$ & $[0.018, 0.065]$ & $[0.018, 0.054]$ \\
\addlinespace[2pt]
G. Landmark geometry & 11 & $0.285 \pm 0.047$ & $0.268 \pm 0.043$ & $\underline{0.048 \pm 0.033}$ & $0.045 \pm 0.030$ \\
& & $[0.236, 0.337]$ & $[0.232, 0.308]$ & $[0.018, 0.086]$ & $[0.024, 0.065]$ \\
\addlinespace[2pt]
H. DMDc & 400 & $0.173 \pm 0.040$ & $0.217 \pm 0.038$ & $\underline{0.024 \pm 0.017}$ & $\underline{0.033 \pm 0.025}$ \\
& & $[0.148, 0.198]$ & $[0.187, 0.251]$ & $[0.009, 0.039]$ & $[0.015, 0.051]$ \\
\addlinespace[2pt]
I. Koopman autoencoder & 211 & $0.254 \pm 0.056$ & $0.513 \pm 0.073$ & $0.089 \pm 0.027$ & $0.104 \pm 0.040$ \\
& & $[0.224, 0.284]$ & $[0.448, 0.562]$ & $[0.060, 0.125]$ & $[0.071, 0.143]$ \\
\midrule
Chance & -- & $0.143$ & $0.143$ & $0.021$ & $0.021$ \\
\bottomrule
\end{tabular}
\end{table*}

\begin{figure*}[htbp]
\centering
\begin{subfigure}[b]{0.51\textwidth}
\centering
\includegraphics[width=\textwidth]{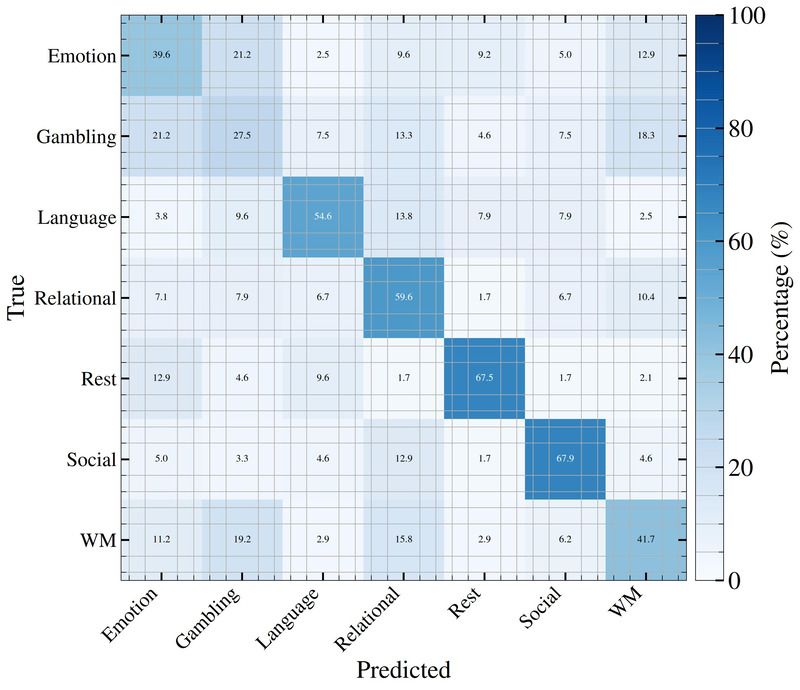}
\caption{Koopman autoencoder confusion matrix.}
\label{fig:stage2-classification-confusion}
\end{subfigure}%
\hfill
\begin{subfigure}[b]{0.44\textwidth}
\centering
\includegraphics[width=\textwidth]{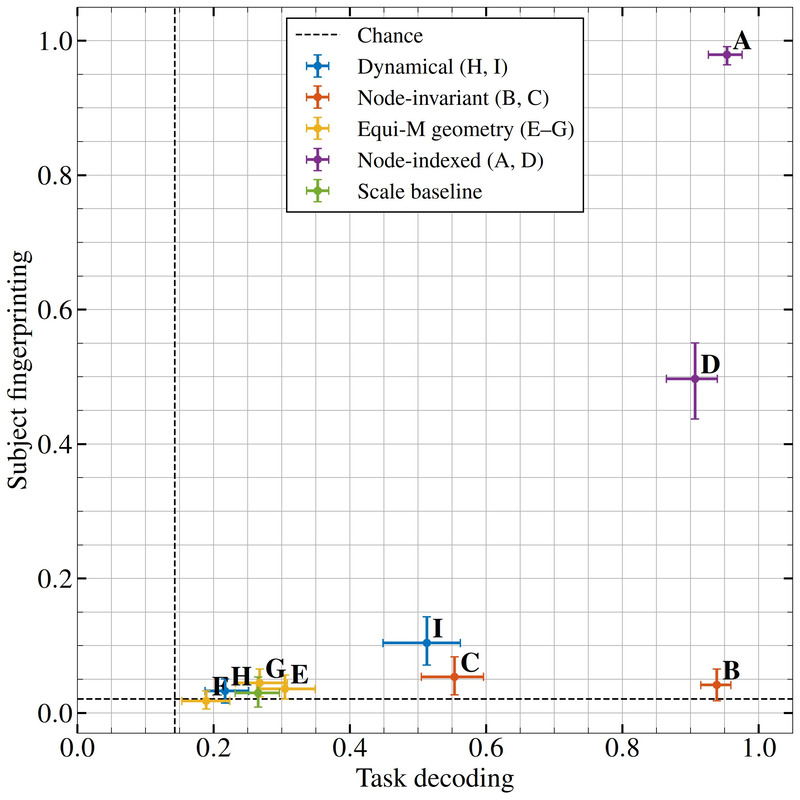}
\caption{Classification accuracy.}
\label{fig:stage2-classification-scatter}
\end{subfigure}
\caption{(a) Confusion matrix for the Koopman autoencoder features (Family~I) under the MLP
classifier. (b) Task decoding versus fingerprinting balanced accuracy under the MLP
classifier across the feature families of~\Cref{tab:classification}. Error bars show the
$95\%$ confidence intervals.}
\label{fig:stage2-classification-confusion-scatter}
\end{figure*}

Within the functional connectomes, task decoding separates the node-level and
spectral baselines from the fractal and dynamical descriptors, as shown in
\Cref{tab:classification}. The raw connectome matrix (Family~A) and local graph measures
(Family~D) achieve the highest accuracies under both LDA and MLP. The eigenspectrum
(Family~B) exhibits a sharp linear-versus-nonlinear split: LDA accuracy is modest,
whereas the MLP matches Families~A and~D. Global graph measures (Family~C) occupy an
intermediate regime. By contrast, the two-dimensional matrix scale baseline already
exceeds chance, and the raw fractal image, Fourier, landmark, and DMDc families
(Families~E--H) remain near this scale baseline. The Koopman autoencoder (Family~I) outperforms
Families~E--H and approaches Family~C under the MLP, indicating that its decoded
representation retains nonlinearly separable condition structure beyond global
coupling scale (\Cref{sec:results:stage3}). In the MLP confusion matrix for the Koopman autoencoder shown
in~\Cref{fig:stage2-classification-confusion}, the Resting state, Social, and Relational
conditions are the three most accurately decoded. This shows that the intermediate
accuracy of Family~I reflects partial separation of a subset of conditions
rather than uniform task discrimination.

Subject fingerprinting sharpens the distinction between node-indexed and node-invariant
features in~\Cref{tab:classification} (see
also~\Cref{fig:stage2-classification-scatter}). Only the raw connectome matrix
(Family~A) and local graph measures (Family~D) achieve fingerprinting accuracy well
above chance. The eigenspectrum (Family~B) occupies the lower-right regime of
\Cref{fig:stage2-classification-scatter} under the MLP, pairing high task decoding with
near-chance fingerprinting. The equi-M geometric descriptors (Families~E--G) and DMDc
(Family~H) cluster in the lower-left regime of~\Cref{fig:stage2-classification-scatter},
at chance level or at the matrix-scale baseline on both benchmarks. This
matches~\citet{Finn2015,Mansour2021}: individual connectome fingerprinting relies on
fine-grained, node-indexed edge profiles across standardized anatomical regions. The
near-chance floor of the equi-M families (Families~E--G) is consistent with this
observation, since they are permutation-invariant by \Cref{prop:permutation-invariance}
and discard regional labels. The permutation-invariant eigenspectrum (Family~B) is
likewise near chance. By contrast, node identity is not required for task decoding,
where the permutation-invariant eigenspectrum (Family~B) matches Families~A and~D under
the MLP. Among Families~E--I, the Koopman autoencoder (Family~I) is the only family
whose $95\%$ confidence intervals exclude chance on fingerprinting under both
classifiers, consistent with its inclusion of node-indexed terminal magnitudes.

\subsubsection{Koopman autoencoder feature attribution}
\label{sec:results:stage3}

\begin{figure*}[htbp]
\centering
\begin{subfigure}[b]{0.48\textwidth}
\centering
\includegraphics[width=\textwidth]{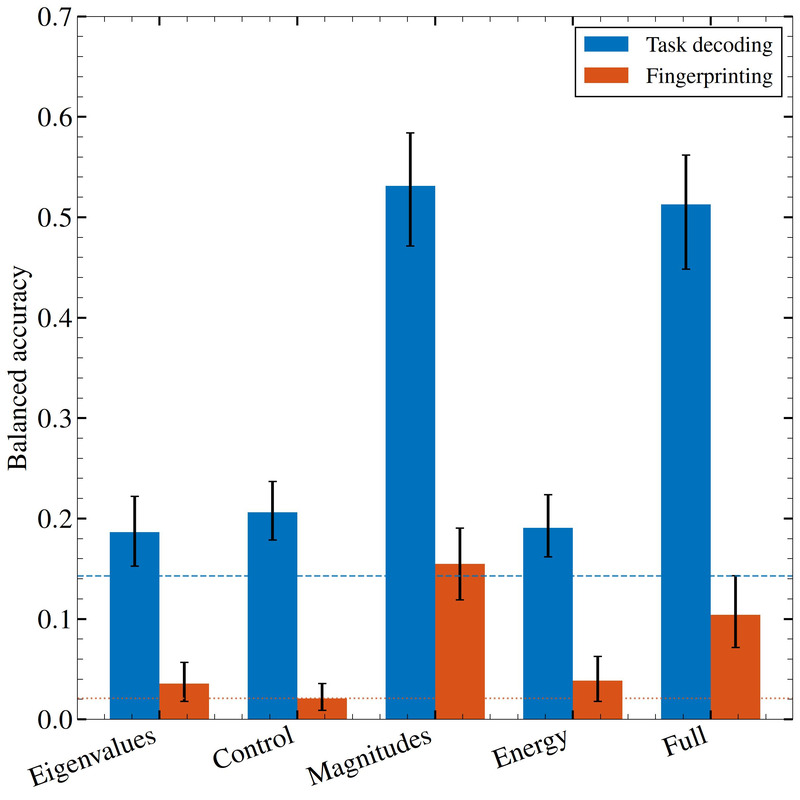}
\caption{Family~I block-wise MLP accuracy.}
\label{fig:stage3-mechanism-blocks}
\end{subfigure}%
\hfill
\begin{subfigure}[b]{0.48\textwidth}
\centering
\includegraphics[width=\textwidth]{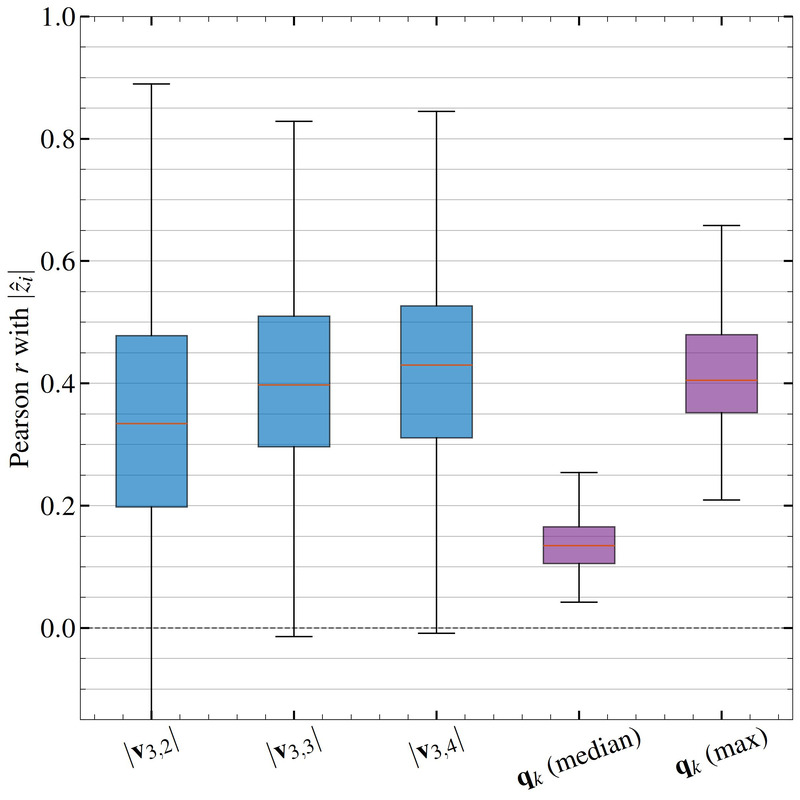}
\caption{Node-space alignment with $\mathcal{P}(\matr{A})$.}
\label{fig:stage3-mechanism-alignment}
\end{subfigure}
\caption{(a) Task decoding and fingerprinting balanced accuracy (MLP) per Family~I
block. The chance baselines ($1/7$ and $1/48$) are shown as dashed lines. (b) Per-connectome
Pearson correlation between $\{|\hat{\vect{z}}|\}$ and the low-order vectors
of~\eqref{eq:v-recurrence}, versus the median and maximum absolute correlation with
eigenvectors $|\vect{q}_k|$ of $\matr{A}$ satisfying $\vect{q}_k \perp \vect{1}$.}
\label{fig:stage3-mechanism}
\end{figure*}

To identify which components of the Koopman autoencoder representation (Family~I) carry the
task-decoding and fingerprinting signal in~\Cref{tab:classification}, we evaluate each of its
four feature blocks separately using the MLP classifier. In
\Cref{fig:stage3-mechanism-blocks} we see that the three node-invariant blocks (leading
eigenvalue moduli, log control sensitivity, and terminal-state energy fractions) remain
near the chance baselines on both task decoding and subject fingerprinting. The
$200$-dimensional terminal node-magnitude block $\{|\hat{z}_i|\}$ alone matches the full
Family~I feature set on both benchmarks. Under the MLP, the node-indexed terminal
magnitudes therefore account for the Family~I accuracy.

To test how strongly $\{|\hat{\vect{z}}|\}$ aligns with the subspace
$\mathcal{P}(\matr{A})$ of~\Cref{prop:trajectory-subspace}, we compute per-connectome
Pearson correlations against the first three nontrivial coefficient vectors
$|\vect{v}_{3,2}|$, $|\vect{v}_{3,3}|$, $|\vect{v}_{3,4}|$ from~\eqref{eq:v-recurrence}
and the eigenvectors $|\vect{q}_k|$ nearly orthogonal to $\vect{1}$, as an
out-of-subspace baseline. We take absolute values componentwise so that all compared
vectors are nonnegative. As seen in~\Cref{fig:stage3-mechanism-alignment} across functional
connectomes, the median correlation increases from $|\vect{v}_{3, 2}|$ to $|\vect{v}_{3,
4}|$ (as higher-order iterates accumulate by step $N$) and exceeds the median absolute
correlation with $|\vect{q}_k|$. Furthermore, to check that the Family~I blocks do not
merely capture scalar node-strength statistics, we use ridge regression to predict three
summary moments: $\norm{\matr{A}\vect{1}}_2$, $\mathrm{std}(\matr{A}\vect{1})$, and
$\vect{1}^T\matr{A}\vect{1}$. As seen in~\Cref{tab:stage3-degree-r2}, log control
sensitivity accounts for most of the explained variance and leading eigenvalue moduli
account for a smaller nonzero share, whereas both $\{|\hat{\vect{z}}|\}$ and
terminal-state energy give $R^2$ near zero with $95\%$ confidence intervals spanning
zero. The spectral and sensitivity blocks thus track global coupling scale like
Families~E--G, while $\{|\hat{\vect{z}}|\}$ captures relative node-indexed spatial
patterns within $\mathcal{P}(\matr{A})$. These block-level results are consistent with
Family~I outperforming Families~E--H on both benchmarks (and Family~B on fingerprinting)
in~\Cref{tab:classification}, while remaining below Families~A and~D (and Family~B on
task decoding): finite-horizon trajectories in $\mathcal{P}(\matr{A})$ have low effective rank
(\Cref{cor:snapshot-svd}), and averaging $\{|\hat{\vect{z}}|\}$ further discards phase and
parameter dependence.

\begin{table*}[htbp]
\centering
\small
\caption{$R^2$ score predicting scalar node-strength moments on functional connectomes
from each Koopman autoencoder (Family~I) block. Shown: $R^2$ scores (first row) and $95\%$
confidence intervals (second row).}
\label{tab:stage3-degree-r2}
\begin{tabular}{@{}lrrrr@{}}
\toprule
\textbf{Feature block} & \textbf{Size} & \textbf{$\norm{\matr{A}\vect{1}}_2$} & \textbf{$\mathrm{std}(\matr{A}\vect{1})$} &
\textbf{$\vect{1}^T \matr{A} \vect{1}$} \\
\midrule
Leading eigenvalue moduli & 3 & $0.155$ & $0.153$ & $0.132$ \\
& & $[0.076, 0.201]$ & $[0.072, 0.199]$ & $[0.059, 0.177]$ \\
\addlinespace[2pt]
Control sensitivity (log) & 5 & $0.361$ & $0.357$ & $0.314$ \\
& & $[0.223, 0.437]$ & $[0.222, 0.437]$ & $[0.166, 0.390]$ \\
\addlinespace[2pt]
Terminal node magnitudes & 200 & $0.083$ & $0.080$ & $0.087$ \\
& & $[-0.009, 0.145]$ & $[-0.014, 0.141]$ & $[-0.008, 0.153]$ \\
\addlinespace[2pt]
Terminal-state energy & 3 & $0.072$ & $0.066$ & $0.062$ \\
& & $[-0.031, 0.139]$ & $[-0.035, 0.132]$ & $[-0.033, 0.122]$ \\
\addlinespace[2pt]
All & 211 & $0.345$ & $0.329$ & $0.300$ \\
& & $[0.217, 0.439]$ & $[0.197, 0.429]$ & $[0.203, 0.377]$ \\
\bottomrule
\end{tabular}
\end{table*}

\section{Conclusions}
\label{sec:conclusions}

We evaluated whether equi-M sets and the orbits of the underlying quadratic map encode
connectome properties, using structural and functional connectomes from the Human
Connectome Project. We found that equi-M sets reliably encode imaging modality, but that
their task information is largely captured by global matrix scale and that they carry
little information about subject identity. Equi-M geometry separates structural from functional connectomes,
and scale-invariant Fourier descriptors do so as well, so boundary shape carries
modality information independent of scale. For functional task decoding and subject
fingerprinting, however, equi-M geometry performs at or near the level of the
matrix-scale baseline. Raw connectivity and local graph measures remain substantially
stronger on both tasks. The eigenspectrum is also permutation-invariant but performs
comparably on task decoding under the MLP, so permutation invariance alone does not
limit task decoding. Within the tasks considered here, equi-M sets therefore behave
as low-rank, permutation-invariant summaries of global connectome properties, such as
scale and edge sign.

The structural results of~\Cref{sec:cqn} help explain these findings. The scaling
law~\eqref{eq:scaling-law} implies that size-based equi-M features partly measure global
matrix scale, which motivated the matrix-scale control. Permutation invariance
(\Cref{prop:permutation-invariance}) removes node identity, and both equi-M geometry and
the eigenspectrum are near chance for fingerprinting, consistent
with~\citet{Finn2015,Mansour2021}. Orbits started from $\vect{z}_0 = \vect{0}$ are
numerically low-rank, so features derived from finite-horizon orbits are dominated by a
few directions. In the interior of $\mathcal{E}(\matr{A})$, \Cref{cor:snapshot-svd}
bounds this effective rank explicitly.

The Koopman autoencoder indicates that the limited decoding accuracy of its features does
not stem from a failure to model the dynamics. With a linear latent state
of dimension $r = 48$, it reproduces equi-M sets across grid resolutions with bounded
multi-step rollout errors. The task and identity signal it recovers resides in its
decoded terminal node magnitudes $\{|\hat{z}_i|\}$, which align with low-order
directions of the trajectory subspace $\mathcal{P}(\matr{A})$. Its node-invariant
spectral and sensitivity features instead track global coupling scale, like the equi-M
geometry features.

To improve the classification power of the equi-M construction, several extensions
follow from these results:
\begin{enumerate}[label=(\roman*)]
\item
\emph{Anatomically anchored driving vectors:} The uniform drive $c\vect{1}$ can be
replaced by driving vectors anchored to cortical subnetworks or anatomical regions. This
breaks exact permutation invariance and excites directions that are weakly represented
in the dominant directions of orbits driven by $c\vect{1}$, which may allow the equi-M set to
capture the node-level information required for subject fingerprinting.

\item
\emph{Node-resolved dynamical features:} Equi-M descriptors can retain per-region
values, such as node magnitudes or escape times, instead of collapsing all regions into
a planar contour. The task and subject signal of the Koopman autoencoder comes from
$\{|\hat{z}_i|\}$ rather than from the binary mask (\Cref{sec:results:stage3}).
Pairing planar equi-M contours with such per-node features may therefore improve
classification performance.

\item
\emph{Cross-subject training:} Each connectome is currently modeled separately, with
$600$ training epochs per connectome. An autoencoder trained across subjects could
provide a shared latent basis, removing per-connectome retraining and allowing features
that depend on the latent coordinates to be compared across subjects.
\end{enumerate}

Several theoretical questions from~\citet{Radulescu2019,Radulescu2025} remain open,
including the connectedness of $\mathcal{E}(\matr{A})$ and the behavior of non-diagonal
slices beyond $c\vect{1}$ forcing and $\vect{z}_0 = \vect{0}$ initialization.
Empirically, our benchmark is restricted to $48$ subjects from a single acquisition
batch and the Schaefer-200 parcellation of the HCP S1200 dataset, where structural and functional matrices also differ in preprocessing and
normalization. Evaluating future dynamical descriptors against connectome matrix and
graph features remains essential to separate topological sensitivity from scaling
effects.

\appendix

\section{Feature extraction and model parameters}
\label{app:features}

This appendix provides full definitions and extraction hyperparameters for the nine
feature families summarized in~\Cref{tab:features}.

\subsection*{Raw connectivity and spectral features}

\textbf{Family A}. The \emph{connectome matrix} entries consist of the $d(d - 1)/2 =
19{,}900$ strictly lower-triangular entries of $\matr{A}$ (the diagonal is zero).
Full connectivity matrices retain all pairwise edge weights and serve as the
highest-information baseline for both the task decoding and subject fingerprinting
benchmarks~\citep{Mansour2021,Hannum2023}.

\textbf{Family B}. The \emph{eigenspectrum} contains the $d = 200$ real eigenvalues of
$\matr{A}$, sorted in increasing order without additional normalization.

\subsection*{Global graph measures}

\textbf{Family C}. Following \citet{Radulescu2025}, we compute eight global graph
measures across three nonnegative matrices: the absolute connectome $|\matr{A}|$, the
positive subgraph $(\matr{A}^{+})_{ij} \coloneqq \max(A_{ij}, 0)$, and the negative
subgraph $(\matr{A}^{-})_{ij} \coloneqq \max(-A_{ij}, 0)$. The negative matrix
$\matr{A}^{-}$ is included because anti-correlations carry classification-relevant
information~\citep{Kazeminejad2020}, and because graph summaries of functional networks
are sensitive to how negative edges are treated~\citep{Hallquist2019}. This gives a
total of $3 \times 8 = 24$ coarse-grained features.

Five measures are node-level (betweenness centrality, eigenvector centrality, weighted
clustering coefficient, strength, and local efficiency) and are averaged over the $d =
200$ nodes. The other three (assortativity, global efficiency, and transitivity) are
scalar whole-network summaries. Except for the weighted clustering coefficient of
\citet{Costantini2014}, these follow the weighted definitions in \citet[Appendix~A,
Table~A1]{Rubinov2010}. For path-based metrics on each nonnegative matrix with entries
$w_{ij}$, edge lengths are defined as $\delta_{ij} \coloneqq 1/w_{ij}$ for $w_{ij} > 0$,
and $\delta_{ij} \coloneqq \infty$ otherwise. Weighted betweenness centrality and
all-pairs shortest-path distances are computed with \texttt{igraph}~\citep{Antonov2026}.
For structural connectomes, $\matr{A}^{+} = \matr{A}$ and $\matr{A}^{-} \equiv 0$, so
the positive-subgraph block duplicates the absolute block and the negative block
vanishes identically. This block structure separates the two modalities, so joint
structural--functional evaluation of Families~C and~D (\Cref{sec:results:stage1}) is
therefore trivially separable.

\subsection*{Local graph measures}

\textbf{Family D}. The local graph family evaluates six standard node-level measures
across the same three nonnegative matrices ($|\matr{A}|$, $\matr{A}^{+}$, and
$\matr{A}^{-}$), retaining all $d = 200$ regional values without spatial averaging. This
yields $3 \times 6 \times 200 = 3{,}600$ features per connectome:
\begin{itemize}[leftmargin=*,nosep]
  \item \emph{node strength}: total incident edge weight (weighted degree)~\citep{Rubinov2010};
  \item \emph{disparity}: concentration of connection weights across incident
    edges~\citep{Serrano2009};
  \item \emph{participation coefficient}: balance of a node's connections across
    communities~\citep{Guimera2005}, using a community partition estimated on $|\matr{A}|$
    via the Leiden algorithm~\citep{Traag2019} (modularity objective, resolution
    $\gamma = 1.0$) and reused across $|\matr{A}|$, $\matr{A}^{+}$, and $\matr{A}^{-}$;
  \item \emph{eigenvector centrality}: node influence from the leading
    eigenvector~\citep{Rubinov2010};
  \item \emph{weighted clustering coefficient}: local triangular
    closure~\citep{Costantini2014};
  \item \emph{local assortativity}: local degree correlation~\citep{Sabek2023}.
\end{itemize}

\subsection*{Equi-M set geometry}

The equi-M set of each connectome $\matr{A}$ is generated by iterating the quadratic
map~\eqref{eq:intro:cqn} from $\vect{z}_0 = \vect{0}$ across a uniform $n_c \times n_c$
discretization of a modality-specific bounding box, with escape threshold
$R_{\mathrm{esc}}$ and maximum iteration count $N$ (\Cref{tab:geometry-parameters}). The
bounding boxes were chosen to contain the equi-M sets of every connectome in the
respective modality, following \citet{Radulescu2025}. The resulting fractal images (see
\Cref{fig:fractals}) were generated with \texttt{netbrot}~\citep{netbrot}.

\textbf{Family E}. A downsampled fractal image is obtained by block-averaging the binary
equi-M set image onto a $32 \times 32$ grid, yielding $1{,}024$ local occupancy features
in $[0, 1]$. This provides a baseline for the planar geometric information present in the
pixel image prior to contour extraction.

\begin{table*}[htbp]
\centering
\caption{Parameters of the equi-M set geometry features.}
\label{tab:geometry-parameters}
\begin{tabular}{@{}lll@{}}
\toprule
\textbf{Parameter} & \textbf{Description} & \textbf{Value} \\
\midrule
$n_c$ & Resolution & $512$ \\
$N$ & Maximum iteration count & $256$ \\
$R_{\mathrm{esc}}$ & Escape radius & $100$ \\
& Functional bounding box & $[-0.03, 0.03] \times [-0.03, 0.03]$ \\
& Structural bounding box & $[-1.0, 0.3] \times [-0.65, 0.65]$ \\
$n_{\mathrm{samples}}$ & Contour resampling points & $128$ \\
$n_{\mathrm{coeffs}}$ & Fourier modes cutoff & $5$ \\
\bottomrule
\end{tabular}
\end{table*}

\textbf{Family F}. The \emph{Fourier geometry} family contains $20$ boundary Fourier
modes extracted from the outer boundary of the equi-M set mask. The contour is
determined using \texttt{OpenCV}~\citep{Bradski2000}, simplified with the
Douglas--Peucker polygonal approximation and resampled to $n_{\mathrm{samples}}$
equidistant points along its perimeter. To guard against discretization artifacts, the
outer contour of the largest connected component by area is retained. Unlike the complex
modes of \citet{Radulescu2025}, the contour is made translation-invariant by subtracting
its mean (omitting the zeroth Fourier mode) and scale-invariant by normalizing to unit
root-mean-square radius. The contour is also circularly shifted to start at its
rightmost point on the real axis, which fixes the Fourier phase. The Fourier features
are obtained by truncating to the lowest modes, $k \in \{\pm 1, \dots, \pm
n_{\mathrm{coeffs}}\}$, and retaining both real and imaginary components.

\textbf{Family G}. The \emph{landmark geometry} family extracts $11$ geometric shape
measures from the same contour, extending the geometry features of~\citet{Radulescu2025}
to capture global shape and planar extent. In~\citet{Radulescu2025}, landmark features for
structural, resting-state, and emotion connectomes were defined as pairwise distances
between cusp-dependent points (such as the cusp and tail tip). However, several of the
additional functional conditions analyzed here yield equi-M sets without an identifiable
cusp, leaving those landmarks undefined. We therefore replace each cusp-dependent
measure with a cusp-invariant analogue and retain the symbols of~\citet{Radulescu2025}
for the shared quantities. The updated landmarks are: the real-axis chord endpoints ($C,
T$), horizontal diameter ($d_{TC}$), vertical diameter ($d_{R\bar{R}}$), elongation
($\epsilon = d_{R\bar{R}} / d_{TC}$), enclosed area ($A$), perimeter ($P$), coordinates
of the highest boundary point ($\Re(R), \Im(R)$), and coordinates of the rightmost
boundary point ($\Re(S), |\Im(S)|$). We note that some of these measures are correlated
with the Fourier descriptors and are retained to preserve the correspondence
with~\citet{Radulescu2025}.

\subsection*{DMDc features}

\textbf{Family H}. The DMDc features are derived from the complex-state analogue
of~\eqref{eq:dmdc-model} fitted directly to the trajectories $\vect{z}_n \in
\mathbb{C}^d$ with scalar control $c \in \mathbb{C}$ (\Cref{sec:koopman:dmdc}), using
the parameters in~\Cref{tab:dmd-parameters}. From the resulting $d \times d$ linear
operator, we extract the $d$ DMDc mode strengths~\citep[Section~3.4]{Proctor2016} and
the $d$ eigenvalue moduli yielding $2d = 400$ dynamic descriptors. The strengths and
eigenvalue moduli are sorted, but not normalized.

The coarser grid, shorter horizon, and tighter structural bounding box relative to the
equi-M geometry features (see~\Cref{tab:geometry-parameters}) suffice for the linear fit
given the low effective rank of the trajectories (\Cref{cor:snapshot-svd}), while
preserving parameter-plane sampling density inside the structural sets.

\begin{table*}[htbp]
\centering
\caption{DMDc feature parameters.}
\label{tab:dmd-parameters}
\begin{tabular}{@{}lll@{}}
\toprule
\textbf{Parameter} & \textbf{Description} & \textbf{Value} \\
\midrule
$n_c$ & Resolution & $64$ \\
$N$ & Maximum iteration count & $32$ \\
$R_{\mathrm{esc}}$ & Escape radius & $100$ \\
$\epsilon$ & Ridge parameter & $10^{-4}$ \\
& Functional bounding box & $[-0.03, 0.03] \times [-0.03, 0.03]$ \\
& Structural bounding box & $[-0.8, 0.3] \times [-0.55, 0.55]$ \\
\bottomrule
\end{tabular}
\end{table*}

\subsection*{Koopman autoencoder features}

\textbf{Family I}. The Koopman autoencoder features are obtained by training the
autoencoder described in~\Cref{sec:koopman:autoencoder}. Constructing invariant features
is difficult for this reduced-order model because latent coordinate systems can rotate
arbitrarily across separately trained connectomes, rendering them unusable across
subjects. We therefore use features that are either invariant to the latent basis or
decoded back into physical state space. They are
\begin{itemize}
\item
\emph{Latent eigenvalues (3 dimensions):} The three largest eigenvalue moduli of the
latent operator $\matr{A}_{\mathrm{lat}} \in \mathbb{R}^{r \times r}$, retaining one
representative per complex-conjugate pair ($\Im(\lambda) \ge 0$). The spectrum is
invariant under invertible latent changes of basis (see \Cref{rem:latent-linearization}).

\item
\emph{Control sensitivity (5 dimensions):} The logarithm of five summary statistics
(mean, standard deviation, median, 90th percentile, maximum) of the sensitivity map
$c \mapsto \norm{\nabla_c \hat{\ell}_N}_2$ with $\nabla_c = (\partial_{\Re c}, \partial_{\Im c})$,
evaluated across the $n_c \times n_c$ parameter grid, where $\hat{\ell}_N$ is the decoded
terminal log-norm of the rollout with control $c$. This map is a finite-horizon analogue
of the parameter gradient of $G_c(\vect{0})$ (\Cref{prop:escape-eigenfunction}).

\item
\emph{Terminal node magnitudes (200 dimensions):} The per-node magnitude
$\{|\hat{z}_i|\}$ of the decoded state at step $N$, averaged over the non-escaping grid
points.

\item
\emph{Terminal-state energy (3 dimensions):} The fraction of total energy captured by
the leading three singular values ($\sigma_k^2 / \sum_j \sigma_j^2$) of the uncentered
interleaved real terminal-state matrix (\Cref{sec:koopman:dmdc}) over the predicted
non-escaping grid points.
\end{itemize}

\begin{table*}[htbp]
\centering
\caption{Koopman autoencoder architecture and training parameters.}
\label{tab:ae-parameters}
\begin{tabular}{@{}lll@{}}
\toprule
\textbf{Parameter} & \textbf{Description} & \textbf{Value} \\
\midrule
\multicolumn{3}{@{}l}{\emph{Observables}} \\
$p$ & POD direction dimension & $24$ \\
$\epsilon_{\mathrm{pod}}$ & POD direction cutoff & $10^{-8}$ \\
$\epsilon_0$ & Log-norm origin regularization & $10^{-2}$ \\
$s$ & Log-norm scale factor & $3.0$ \\
\midrule
\multicolumn{3}{@{}l}{\emph{Architecture}} \\
$r$ & Latent dimension & $48$ \\
$d_c$ & Control feature width & $32$ \\
$L_c$ & Control branch depth & $1$ \\
$\alpha$ & Control blending parameter & $0.5$ \\
$L_h$ & Hidden layers (encoder / decoder) & $2$ / $1$ \\
$d_h$ & Hidden layer width & $256$ \\
$\omega$ & Sine activation frequencies (encoder / decoder) & $(4, 1)$ / $1$ \\
\midrule
\multicolumn{3}{@{}l}{\emph{Training}} \\
& Batch size & $1024$ \\
& Optimizer & Adam \\
& Learning rate & $2 \times 10^{-3}$ \\
& Learning rate schedule & Cosine annealing \\
& Gradient clipping norm & $5$ \\
$N_{\mathrm{epoch}}$ & Epochs per stage & $100$ \\
$H$ & Rollout prediction horizons & $\{2, 4, 8, 31\}$ \\
$N$ & Maximum iteration count & $32$ \\
$\gamma_{\mathrm{rec}}, \gamma_{\mathrm{lin}}, \gamma_{\mathrm{pre}}$ & Loss weights & $1, 1, 1$ \\
& Trajectory-disjoint split & $80\% / 10\% / 10\%$ \\
\bottomrule
\end{tabular}
\end{table*}

Each connectome is modeled separately using the architecture and staged training
schedule of~\Cref{sec:koopman:autoencoder,sec:koopman:training}, with the parameter grid
partitioned into trajectory-disjoint training, validation, and held-out subsets ($80\% /
10\% / 10\%$). Optimization proceeds across the two initialization stages and four
prediction horizons $H \in \{2, 4, 8, 31\}$ ($H = N - 1$), totaling $600$ epochs per
connectome. \Cref{tab:ae-parameters} summarizes the observable, architectural, and
training hyperparameters, while the domain, escape radius, and ridge penalty match
\Cref{tab:dmd-parameters}. Larger POD dimensions ($p \in \{36, 48, 64\}$) were also
tested to match~\Cref{fig:spectral_energy_rank} and degraded the reconstruction, so $p =
24$ is used throughout.

\section*{Acknowledgements}

This research was supported by the project ``Romanian Hub for Artificial Intelligence -
HRIA'', Smart Growth, Digitization and Financial Instruments Program, 2021-2027, MySMIS
no. 351416 (Fikl, Kaslik).

\section*{CRediT authorship contribution statement}

\textbf{Vlad Aramba\commabelow{s}a:} Methodology, Software, Formal analysis,
Investigation, Visualization, Writing -- original draft.
\textbf{Alexandru Fikl:} Conceptualization, Supervision, Methodology, Software,
Validation, Writing -- original draft.
\textbf{Eva Kaslik:} Conceptualization, Supervision, Funding acquisition, Writing --
review \& editing.

\section*{Declaration of competing interest}

The authors declare that they have no known competing financial interests or personal
relationships that could have appeared to influence the work reported in this paper.

\section*{Data availability}

The software and feature files developed and used in this study are openly available in
the Zenodo repository at
\href{https://doi.org/10.5281/zenodo.24530423}{https://doi.org/10.5281/zenodo.24530423}
(version 2026.1). This archive includes all source code and documentation required to
reproduce the results, and is released under the MIT License. The Human Connectome
Project data matrices used in the study are available from the corresponding author upon
reasonable request.

\section*{Declaration of generative AI and AI-assisted technologies in the manuscript
preparation process}

During the preparation of this work the authors used Claude (Anthropic) and Hydrogen
(Google) to revise the wording of the manuscript text and to review the manuscript for
consistency. After using these tools, the authors reviewed and edited the content as
needed and take full responsibility for the content of the published article.

\bibliographystyle{elsarticle-num-names}
\bibliography{main}

\end{document}